\documentclass[a4paper,11pt]{article}
\pdfoutput=1 

\usepackage{jcappub}

\usepackage[T1]{fontenc}
\usepackage{bm}
\usepackage{physics}
\usepackage{mathrsfs}
\usepackage{csquotes}
\usepackage{xcolor}
\usepackage{tikz, tikz-3dplot}
\usepackage{graphicx}
\usepackage{subcaption}
\usepackage{float}
\usepackage{soul}

\definecolor{rosewood}{rgb}{0.4, 0.0, 0.04}
\definecolor{pyblue}{RGB}{31, 119, 180}
\definecolor{pyorange}{RGB}{255, 127, 14}
\definecolor{pygreen}{RGB}{44, 160, 44}
\definecolor{pyred}{RGB}{214, 39, 40}
\definecolor{lightgray}{gray}{0.9}
\definecolor{violet}{RGB}{127, 0, 255}

\colorlet{lightpyblue}{pyblue!30!white}
\colorlet{lightpyred}{pyred!30!white}
\colorlet{lightpygreen}{pygreen!30!white}

\usepackage{hyperref}
\hypersetup{
    pdfencoding=unicode,
    colorlinks=true,
    urlcolor=blue,
    linkcolor=blue,
    citecolor=blue, 
    pdftitle={Nonlinear Evolution of Cosmological Collider Signals in the Parity-Odd Matter Trispectrum},
    pdfauthor={Philipp Fritsch, Sha Azyzy, Drew Jamieson, Eiichiro Komatsu and Denis Werth},
    pdfdisplaydoctitle=true,
    pdfstartview=FitH,
    linktocpage=true
}

\def \k {\bm{k}}

\def \s {\bm{s}}

\def \q {\bm{q}}

\def \d {\text{d}}

\def \A {\mathcal{A}}

\def \D {\mathcal{D}}
\def \E {\mathcal{E}}

\def \O {\mathcal{O}}
\def \P {\mathcal{P}}

\def \T {\mathcal{T}}

\def \Mpl {M_{\mathrm{pl}}}
\def \fnl {f_{\mathrm{NL}}}
\def \kp {k_{\mathrm{p}}}
\def \cs {c_{\mathrm{s}}}
\def \i {\mathrm{i}}

\title{Nonlinear Evolution of Cosmological Collider Signals in the Parity-Odd Matter Trispectrum}

\author[1,\dagger]{Philipp Fritsch,% 
\note[$\dagger$]{phi.fritsch@campus.lmu.de}}
\author[1, 2, \star]{Sha Azyzy,%
\note[$\star$]{sazyzy@mpa-garching.mpg.de}}
\author[3]{Drew Jamieson,}
\author[1, 2, 4]{Eiichiro Komatsu}
\author[5, 6]{and Denis Werth}

\affiliation[1]{Faculty of Physics, Ludwig-Maximilians-Universität München, Schellingstr.~4, 80799 Munich, Germany}
\affiliation[2]{Max Planck Institute for Astrophysics, Karl-Schwarzschild-Str.~1, 85748 Garching, Germany}
\affiliation[3]{Perimeter Institute for Theoretical Physics, 31 Caroline Street North, Waterloo, Ontario N2L 2Y5, Canada}
\affiliation[4]{Kavli Institute for the Physics and Mathematics of the Universe (Kavli IPMU, WPI), Todai Institutes for Advanced Study, The University of Tokyo, Kashiwa 277-8583, Japan}
\affiliation[5]{Max Planck Institute for Physics, Werner-Heisenberg-Institut, 85748 Garching, Germany}
\affiliation[6]{Max Planck-IAS-NTU Center for Particle Physics, Cosmology and Geometry, 85748 Garching, Germany}

\abstract{
Parity violation in the primordial Universe opens a unique window into new physics during inflation. For scalar perturbations, the 4-point correlation function, or the trispectrum, is the lowest-order correlation function capable of probing parity violation. We investigate the nonlinear gravitational evolution of the matter distribution with a primordial parity-odd trispectrum generated by a massive vector field with a helical chemical potential, featuring a characteristic low-speed-collider resonance and oscillations. We compute the resulting parity-odd matter trispectrum and examine the survival of these primordial signatures in the framework of the effective field theory of large-scale structure at 1-loop order. We find that the primordial Gaussian signal-to-noise ratio is maximised in mildly collapsed configurations, reflecting the low-speed-collider signal. At $z=0.5$, nonlinear corrections produce deviations of approximately $30$--$40\%$ from the linear prediction already at $k=0.1\,h\,\mathrm{Mpc}^{-1}$, depending on the momentum configuration, and can reverse the sign of the trispectrum. The cosmological collider signal is preserved on large scales, while toward smaller scales, nonlinear gravitational mode coupling induces a phase shift, alters the observed oscillatory frequency, and fills regions where the primordial signal is strongly suppressed. Our results highlight the importance of accounting for nonlinear gravitational evolution when searching for inflationary collider signatures.
}

\begin{document}

\setlength{\parskip}{0pt}
\setlength{\parindent}{1.5em}
\maketitle
\flushbottom

\section{Introduction} 
\label{sec:intro}

Inflation provides a compelling explanation for the origin of the primordial fluctuations~\cite{Mukhanov:1981xt, Hawking:1982cz, Starobinsky:1982ee, Guth:1982ec, Bardeen:1983qw}. Observations of the cosmic microwave background (CMB) show that these fluctuations are nearly scale invariant, adiabatic and Gaussian~\cite{Komatsu:2014ioa, Planck:2018inflation, Planck:2019nonGaussianity}, as predicted by the simplest single-field models~\cite{Maldacena:2002vr, Baumann:2022mni}. Additional fields and interactions during inflation show up only in higher-point correlations. Measuring these non-Gaussian correlations is the most direct way to learn about the particle content of the inflationary era. New particles leave characteristic imprints in the soft limits of the correlators, which encode their masses and spins. This is the idea behind the {\it cosmological collider}~\cite{Chen:2009zp, Noumi:2012vr, Arkani-Hamed:2015bza}.

Symmetries sharpen this search. Parity is a natural target: it is violated by the weak interactions~\cite{Wu_1957, Garwin:1957hc}, and there is no reason why it should be respected by the physics of inflation. In the tensor sector, parity violation can produce chiral gravitational waves, which source parity-odd $TB$ and $EB$ correlations in the CMB~\cite{LueWangKamionkowski1999, Saito:2007kt, GluscevicKamionkowski2010, Komatsu:2022nvu} and leave imprints in the clustering of galaxies~\cite{Jeong:2012fossils, Schmidt:2014tidal} and in their intrinsic alignments~\cite{Biagetti:2020alignments}. CMB signals also arise from cosmic birefringence, a rotation of the plane of the linear polarisation as the CMB photons propagate~\cite{Minami_2020, Diego_2022, Eskilt_2022, Diego-Palazuelos:2025dmh}. 

For scalar fluctuations, the situation is more subtle. The momenta of the 2- or 3-point function lie in a plane, and a parity transformation of a planar configuration is equivalent to a rotation. The lowest-order scalar correlation function that is sensitive to parity is therefore the 4-point function, or {\it trispectrum}, whose four momenta form a tetrahedron that is generically distinct from its mirror image~\cite{Shiraishi_2016, Cahn:2021ltp}. In Fourier space, parity violation appears in the imaginary part of the trispectrum. It can be probed with the trispectrum of the CMB temperature and polarisation~\cite{Philcox:2023ffy, Philcox:2023ypl} and, potentially more powerfully, with large-scale structure (LSS)~\cite{Cahn:2021ltp,Philcox_2022, Hou:2022wfj, Slepian:2025kbb, Krolewski:2024paz, Hou:2025cey, Gao:2026test}, which contains many more modes. Measurements of the parity-odd 4-point function of BOSS and DESI galaxies have shown intriguing hints of parity violation~\cite{Philcox_2022, Hou:2022wfj, Slepian:2025kbb}. Their significance, however, depends on the analysis method and on the estimate of the covariance~\cite{Krolewski:2024paz, Hou:2025cey}, and more recent analyses of DESI data, as well as tests with compressed 4-point statistics, are consistent with parity conservation~\cite{Hou:2025cey, Gao:2026test}. So far, these searches have relied either on model-independent estimators, with covariances calibrated on mock catalogues, or on model-dependent templates restricted to linear scales~\cite{Philcox_2022}.

To make full use of LSS, model-dependent predictions must be extended into the mildly nonlinear regime. Gravity respects parity, so it cannot create a parity-odd trispectrum from Gaussian initial conditions. It does, however, reprocess a primordial one: nonlinear evolution couples modes of different wavelengths and therefore mixes the signal at different momentum configurations. The 1-loop parity-odd matter trispectrum was recently derived~\cite{Azyzy:2025zif} in the effective field theory of large-scale structure (EFTofLSS)~\cite{Baumann_2012, Carrasco_2012}, and evaluated for a phenomenological primordial template. The natural next step, and the aim of this paper, is to apply it to a signal that is predicted by a concrete model of inflation and that carries the fingerprints of new particles. 

In this paper, we consider the parity-odd trispectrum generated by the exchange of a massive spin-1 field with a helical chemical potential~\cite{Jazayeri:2023kji, Qin:2025xct}. The chemical potential splits the two helicities of the vector, and its coupling to the Goldstone boson of broken time translations transfers this chirality to the curvature perturbation. When the Goldstone propagates with a small sound speed, $\cs\ll1$, the vector can be integrated out. The resulting single-field theory contains spatially non-local, parity-odd interactions, which evade the no-go theorem for parity violation at tree level~\cite{Liu:2019fag, Cabass:2022rhr}. The signal has two characteristic features, a resonance in mildly collapsed configurations and oscillations that are periodic in a ratio of momentum rather than its logarithm~\cite{Jazayeri:2022kjy, Jazayeri:2023xcj}, whose positions are fixed by the mass and the chemical potential of the vector. This makes it an ideal test case. If these features survive nonlinear evolution, they can be used to measure the properties of the exchanged field. If they do not, they will bias any analysis that ignores nonlinearities.

\paragraph{Summary of results.} Our main results are the following:

\begin{itemize}
    \item {\it Shape of the primordial signal.} The full template, summed over the $s$-, $t$- and $u$-channels, is concentrated in mildly collapsed configurations. It vanishes whenever three of the four external momenta have equal magnitudes, and is strongly suppressed near the regular tetrahedron. Deep in the collapsed limit, the exponentially damped resonance gives way to a power-law tail from the crossed channels. 
    \item {\it Nonlinear evolution at fixed scale.} At $z=0.5$, the size of the 1-loop correction depends strongly on the shape of the tetrahedron. For the configuration maximising the primordial signal-to-noise ratio, nonlinear evolution reduces the matter trispectrum amplitude by approximately $40\%$ relative to the linear prediction at $k=0.1\,h\,\mathrm{Mpc}^{-1}$, and reverses its sign around $k\simeq0.16\,h\,\mathrm{Mpc}^{-1}$.
    \item {\it Fate of the collider oscillations. } At $k=0.05~h\, \mathrm{Mpc}^{-1}$, the zeros of the oscillating signal are unchanged by nonlinear evolution. At $k=0.2~h\, \mathrm{Mpc}^{-1}$, they are displaced. The distortion comes from the non-factorisable loop terms, which sample configurations in which the primordial signal is less suppressed.
    \item {\it Dependence on mass and chemical potential.} As for the primordial template, the chemical potential, $\kappa$, sets the frequency of the oscillations while the damping of the signal toward the collapsed limit is controlled by $\sqrt{m^2-\kappa^2}$, where $m$ is the mass of the vector field. Where the linear signal is exponentially small, mode coupling fills it in, producing corrections that are large in relative terms but small in absolute ones. 
\end{itemize}

\paragraph{Outline.} The paper is organised as follows. In section~\ref{sec:theory}, we review the model and describe the shape of the primordial parity-odd trispectrum. In section~\ref{sec: parity-violating matter trispectrum}, we review the general 1-loop EFTofLSS framework for the parity-odd matter trispectrum. In section~\ref{sec:results}, we apply this framework to our model, present the numerical results, and investigate the fate of the cosmological collider signal. We conclude in section~\ref{sec:conclusions}. Additional plots of the collider oscillations on a linear axis are provided in appendix~\ref{app: linear scale}.

\paragraph{Notation and conventions.} We use natural units, $\hbar=c=1$, and $\Mpl$ denotes the reduced Planck mass. During inflation, $t$ is cosmic time, $\tau$ is conformal time defined by $\dd\tau\equiv \dd t/a$, where $a=-1/(H\tau)$ is the scale factor and $H$ is the Hubble rate. Overdots and primes denote derivatives with respect to $t$ and $\tau$. Three-vectors are in boldface, with magnitudes $k\equiv \|\k\|$, and we write $\k_{12\cdots n} \equiv \k_1+\k_2+\cdots+\k_n$ and $k_{ij} \equiv \|\k_i+\k_j\|$. The three diagonals of the momentum tetrahedron are $s\equiv k_{12}, t\equiv k_{13}$ and $u\equiv k_{14}$, and $K_T\equiv k_1+k_2+k_3+k_4$. A prime on a correlation function denotes that the momentum-conserving factor $(2\pi)^3 \delta_{\mathrm{D}}^{(3)}$ has been removed. The dimensionless power spectrum of the curvature perturbation is $\P_\zeta\equiv k^3 P_\zeta(k)/(2\pi^2)$. We set $n_{\rm s}=1$ so that $\P_\zeta=A_{\rm s}$. We write $\int_{\bm{q}} \equiv \int \d^3q/(2\pi)^3$. In sections~\ref{sec: parity-violating matter trispectrum} and~\ref{sec:results}, wavenumbers are in units of $h\,\mathrm{Mpc}^{-1}$.

\section{Chirality from a Massive Helical Vector} 
\label{sec:theory}

In single-clock inflation, unitarity, scale invariance and locality together forbid any parity-odd signal at tree level~\cite{Liu:2019fag, Cabass:2022rhr}. This no-go theorem can be evaded by introducing additional fields; to obtain a parity-odd signal, their dynamics or interactions must also violate parity. Here this is achieved through a helicity-dependent chemical potential. In this section, we review a minimal ultraviolet (UV) completion that generates a primordial parity-violating signal: a massive spin-$1$ field with a helical chemical potential, coupled to the observable curvature perturbation with a boost-breaking, reduced sound speed~\cite{Jazayeri:2023kji}. Section~\ref{subsec: chemical potential} reviews the model and its perturbativity bounds. Section~\ref{subsec: primordial trispectrum template} reviews the resulting primordial parity-odd trispectrum template, used as the primordial input for the nonlinear matter trispectrum of section~\ref{sec: parity-violating matter trispectrum}.

\subsection{Massive vector field with a helical chemical potential}
\label{subsec: chemical potential}

\paragraph{Curvature perturbation sector.} We consider the effective field theory (EFT) of inflationary fluctuations~\cite{Creminelli:2006xe, Cheung:2007st}. In the decoupling limit, the Goldstone boson $\pi$ of spontaneously broken time translations has canonically normalised fluctuation $\pi_c \equiv \cs^{-3/2} f_\pi^2 \pi$, with quadratic action, together with self-interaction terms $S_\pi^{\rm int}$:
\begin{equation}
    S_\pi = \int \dd t \dd[3]{x} a^3 \left[\frac{1}{2}\dot{\pi}_c^2 - \frac{\cs^2}{2}\frac{(\partial_i \pi_c)^2}{a^2}\right] + S_\pi^{\mathrm{int}} \,,
\end{equation}
where $\cs \leq1$ is the sound speed and $f_\pi^4 \equiv 2\cs \Mpl^2 |\dot{H}|$ is the symmetry-breaking scale, which fixes the primordial scalar amplitude of the dimensionless power spectrum $(2\pi)^2 \P_\zeta = (H/f_\pi)^4$. At first order, the Goldstone boson is linearly related to the observed curvature perturbations, $\zeta = -H\cs^{3/2} f_\pi^{-2}\pi_c + \O(\pi_c^2)$. Nonlinearly realised boosts fix $S_\pi^{\mathrm{int}} \supset \dot{\pi}_c (\partial_i\pi_c)^2/a^2$, which generates the familiar parity-even result for the equilateral non-Gaussianity parameter $\fnl\propto \cs^{-2}$~\cite{Cheung:2007st}. A reduced sound speed is not itself a source of parity violation; it is what makes the vector-exchange signal below parametrically large.

\paragraph{Massive vector sector.} We add a massive spin-$1$ field $\sigma_\mu$ of Proca type, with a Chern-Simons coupling to the foliation defined by the scalar clock: 
\begin{equation}
\label{eq: sigma sector}
    S_\sigma = \int \dd[4]{x}\sqrt{-g} \left[-\frac{1}{4} F_{\mu\nu}^2 - \frac{1}{2}m^2\sigma_\mu^2 + \frac{\kappa t}{4} F_{\mu\nu}\tilde{F}^{\mu\nu}\right] \,,
\end{equation}
with $\tilde{F}^{\mu\nu} = \tfrac{1}{2} \E^{\mu\nu\alpha\beta}F_{\alpha\beta}$, where $\E^{\mu\nu\alpha\beta} =\epsilon^{\mu\nu\alpha\beta}/\sqrt{-g}$ is the Levi-Civita tensor (with $\epsilon^{0123} = +1$). The explicit $t$-dependence breaks only time diffeomorphisms, so eq.~\eqref{eq: sigma sector} is a legitimate unitary-gauge operator. It descends from a shift-symmetric, dimension-$5$ coupling $\phi F \tilde{F}/\Lambda_\kappa$ once the inflaton $\phi$ acquires its background velocity, $\kappa=\dot{\phi}_0/\Lambda_\kappa$, as in axion-gauge-field constructions~\cite{Anber:2006xt, Anber:2009ua, Barnaby:2010vf, Barnaby:2011vw, Barnaby:2011qe, Barnaby:2012tk} (also see ref.~\cite{Sorbo:2011rz, Cook:2011hg, Anber:2012du} for the related parity-violating signals), here applied to a massive vector. The (Fourier-space) transverse helicity modes $\sigma_{\pm, k}(\tau)$ decouple, 
\begin{equation}
    \sigma_{\pm, k}^{\prime \prime} + [k^2 \pm 2ak\kappa+a^2m^2]\sigma_{\pm, k}=0 \,.
\end{equation}
The dispersion relation is given by $\omega_\pm^2(\kp) = (\kp\pm\kappa)^2+m^2-\kappa^2$, where $\kp\equiv k/a$ is the physical momentum: the chemical potential shifts the two helicities' physical momenta in opposite directions, which is the entire origin of parity violation in the model. For $\kappa>m$, one helicity is transiently tachyonic; therefore we restrict to $\kappa\leq m$, where both helicities behave qualitatively alike but remain split by $\kappa$.

\paragraph{Mixing with $\zeta$.} The vector field couples to the curvature perturbation through the interactions~\cite{Jazayeri:2023kji}
\begin{equation}
\label{eq: mixing sector}
    S_{\pi\sigma} = \int\dd t \dd[3]{x} a^3 \left[\rho \frac{\partial_i \pi_c}{a^2}\sigma_i - \frac{1}{\Lambda_1}\dot{\pi}_c \frac{\partial_i\pi_c}{a^2}\sigma_i + \frac{1}{\Lambda_2^3}\frac{\partial_j \dot{\pi}_c \partial_i\partial_j\pi_c}{a^4}\sigma_i + \frac{1}{\Lambda_3^3}\ddot{\pi}_c \frac{\partial_i \dot{\pi}_c}{a^2} \sigma_i\right] \,,
\end{equation}
where $\pi_c$ is related to $\zeta$ as above. The first term mixes $\pi_c$ and $\sigma_i$ at linear order, with strength $\rho$. The second is a cubic interaction whose strength is fixed by the same parameter, $\Lambda_1^{-1}=\cs^{3/2}\rho/f_\pi^2$. The last two are cubic interactions with independent strengths, set by the energy scales $\Lambda_2$ and $\Lambda_3$. These interactions are themselves parity even. Parity violation enters only through the chemical potential $\kappa$, which makes the two helicities of $\sigma_i$ propagate differently. Exchanging $\sigma_i$ between pairs of $\zeta$ fluctuations therefore produces a parity-odd trispectrum. 

\paragraph{Perturbativity bounds.} Comparing each term in eq.~\eqref{eq: mixing sector} against the Goldstone kinetic term at horizon crossing, $\omega\simeq H$, one finds~\cite{Jazayeri:2023kji} (see ref.~\cite{Pinol:2023oux} for the general method):
\begin{equation}
\label{eq: perturbativity bounds}
    \frac{\rho}{H} \leq \sqrt{\cs}\,, \quad \frac{H}{\Lambda_2} \leq \cs^{4/3} \,, \quad \frac{H}{\Lambda_3} \leq \cs^{2/3} \,,
\end{equation}
together with the Goldstone strong-coupling scale $\Lambda_\star \approx 100 \cs H$, above which $m$ cannot be pushed~\cite{Baumann:2011su, Pinol:2023oux}. Saturating eq.~\eqref{eq: perturbativity bounds}, the quadratic mixing $\rho$ (and the cubic term it fixes) gives $\tau_{\mathrm{NL, -}} \leq \cs^2 \kappa/H$, which is observationally irrelevant. Here, $\tau_{\mathrm{NL, -}}$ estimates the amplitude of the parity-odd trispectrum. However, the dimension-$7$ operators are not tied to $\rho$ and can saturate $\tau_{\mathrm{NL, -}} \leq \cs^6 \kappa/H\, \P_\zeta^{-1} = \O(10^2-10^3)$ for $\cs\simeq 0.1$, comparable to existing bounds on the parity-even trispectrum~\cite{Planck:2013wtn, Feng:2015pva, Marzouk:2022utf, Philcox:2025wts}. We therefore focus below on the dimension-$7$ interaction fixed by $\Lambda_2$. The one fixed by $\Lambda_3$ gives a similar shape.  

\subsection{Primordial parity-odd trispectrum template}
\label{subsec: primordial trispectrum template}

\paragraph{Method: low-speed-collider and emergent non-locality.} The physics simplifies in the regime $m\leq H/\cs$, called the \textit{low-speed-collider regime}~\cite{Jazayeri:2022kjy, Jazayeri:2023xcj}. There, the vector field responds faster than $\pi_c$ relaxes once it exits its own sound horizon, and can be integrated out instantaneously. Expanding the resulting effective action in powers of $(\partial_t^2+H\partial_t)/\D$, where $\D_{ij}$ is the (Fourier-space) kinetic operator of $\sigma_i$, gives a single-field EFT for $\pi_c$, local in time but non-local in space. At leading order, the exchange of $\sigma_i$ is replaced by the vertex $\D_{ij}^{-1} = [\D_{\mathrm{+}}^{-1}]_{ij}+[\D_{-}^{-1}]_{ij}$.
Here, $\D_+$ is the parity-even part, which is not the focus of this work, while $\D_{-}$ is the parity-odd part given by
\begin{equation}
    [\D_{-}^{-1}]_{ij} = \frac{2\kappa \epsilon_{ij\ell}\partial_\ell/a}{(-\partial_i^2/a^2+m^2)^2+4\kappa^2\partial_i^2/a^2} \,.
\end{equation}
Since $[\D_{-}^{-1}]_{ij}$ is regular as $k\to0$, this single-field theory generates a genuine parity-odd self-interaction for $\pi_c$ alone, seemingly excluded by the single-field no-go theorem. 

Evading the no-go theorem requires two distinct ingredients. The first is parity violation in the action itself, here the chemical potential, whose size is set by the dimension-$5$ operator, $\kappa=\dot\phi_0/\Lambda_\kappa$: $[\D_{-}^{-1}]_{ij}\propto\kappa$, and the residue that fixes the trispectrum (eq.~\eqref{eq: tau_c pole} below) vanishes for $\kappa=0$. The second is a violation of the theorem's assumption of local interactions. Integrating out a heavy field usually preserves locality order by order: its propagator can be expanded in $\partial_i^2/(a^2m^2)$, giving a tower of local operators, each subject to the theorem. In the low-speed-collider regime this expansion fails. At sound-horizon crossing the Goldstone frequency, $\omega\simeq\cs k/a\simeq H$, lies well below $m$, so $\sigma_i$ can be integrated out instantaneously, but the physical momentum, $k/a\simeq H/\cs\gtrsim m$, does not, so the full gradient dependence of $[\D_{-}^{-1}]_{ij}$ must be kept. The resulting EFT is local in time but non-local in space. Neither ingredient suffices alone: for $\kappa=0$, $[\D_{+}^{-1}]_{ij}$ is equally non-local but parity even,
while for $m\gg H/\cs$ at fixed $\kappa/m<1$ the gradient expansion converges: the parity-odd self-interactions it generates are then local, their contributions to the trispectrum vanish order by order, and the signal survives only non-perturbatively in $1/m$, suppressed by $\exp\left(-\sqrt{\alpha_m^2-\alpha_\kappa^2}\,K_T/s\right)$. The exact UV computation of the resulting trispectrum, including the parity-even contribution, has been performed in ref.~\cite{Qin:2025xct}.

The primordial trispectrum sourced by eq.~\eqref{eq: mixing sector} is computed using the Schwinger-Keldysh formalism. The single-time integrand for the $s$-channel diagram is analytic in the complex $\tau$-plane except for a pole at
\begin{equation}
\label{eq: tau_c pole}
    s\tau_c = -\frac{\kappa}{H} + \i \frac{m}{H} \sqrt{1-\frac{\kappa^2}{m^2}} \,.
\end{equation}
Wick rotating the integration contour, the entire parity-odd trispectrum is fixed by the residue at $\tau_c$. Setting $\kappa\to0$ moves $\tau_c$ onto the imaginary axis and the residue vanishes identically, consistent with the no-go theorem.

\paragraph{Template.} We introduce the dimensionless primordial trispectrum $\T$ by 
\begin{equation} \label{eq:template}
    \langle \zeta_{\k_1} \cdots \zeta_{\k_4} \rangle' \equiv T_{\zeta}(\k_1, \ldots, \k_4) = (2\pi)^3 \, \P_\zeta^3 \, \frac{(K_T/4)^3}{(k_1k_2k_3 k_4)^3} \, \T(\k_1, \ldots, \k_4) \,.
\end{equation}

We decompose the dimensionless trispectrum as
$\mathcal T=\mathcal T_++\mathrm{i}\mathcal T_-$,
where $\mathcal T_+$ and $\mathcal T_-$ are the real parity-even and parity-odd components, respectively. The leading-order parity-odd contribution is a sum over three exchange channels, 
\begin{equation}
  \mathcal T_{-}=\mathcal A_{-}\Big[\Pi_s(\{\k_i\})\,F_s(\{k_i\},s)
  +\Pi_t(\{\k_i\})\,F_t(\{k_i\},t)+\Pi_u(\{\k_i\})\,F_u(\{k_i\},u)\Big]\,,
  \label{eq:TPO}
\end{equation}
where the amplitude $\A_{-}$, the kinematic polarisation factor $\Pi_s$ and the form factor $F_s$ in the $s$-channel are given by ref.~\cite{Jazayeri:2023kji}
\begin{equation}
    \begin{aligned}
        \A_{-} &= \frac{1}{(2\pi)^2\cs^2 \P_\zeta} \left(\frac{H}{\Lambda_2}\right)^6 \left(\frac{\kappa}{H}\right) \left(\frac{m}{H}\right)^4 \,, \\
        \Pi_s(\{\k_i\}) &= \s \cdot (\k_1 \times \k_3) (\k_1 \cdot \k_2) (\k_3 \cdot \k_4) \,, \\
        F_s(\{k_i\}, s) &= \frac{4(k_1-k_2)(k_3-k_4)}{K_T^3 s^2} \Im \left[e^{\i\cs K_T \tau_c} \frac{\i\pi(H\tau_c)^6(\i K_{12}+\cs k_1k_2\tau_c)(\i K_{34}+\cs k_3k_4\tau_c)}{m^4 \kappa(\kappa+sH\tau_c)}\right] \,,
    \end{aligned}
    \label{eq:template-expression}
\end{equation}
with $K_{ij}\equiv k_i+k_j$ and $\tau_c$ given in eq.~\eqref{eq: tau_c pole}. The $t$- and $u$-channels are obtained by the relabelings $2\leftrightarrow3$ and $2\leftrightarrow4$, with $\bm{s} \to \bm{t} \equiv \k_1 + \k_3$ and $\bm{s} \to \bm{u} \equiv \k_1 + \k_4$ (in particular $\tau_c\to s\tau_c/t$ and $s\tau_c/u$). 

Two structural features are worth emphasising. First, $\mathcal A_-$ and $F_s$ are real, while the kinematic factor $\Pi_s$ changes sign under parity. Consequently, $\mathcal T_-$ is real and parity odd, contributing to the imaginary part of the full trispectrum.
Second, all of the angular (chirality) information of the $s$-channel sits in the kinematic factor $\Pi_s$, a triple product that vanishes whenever $\bm{s}$, $\k_1$ and $\k_3$ are coplanar: parity violation requires a genuinely three-dimensional, non-planar tetrahedron. The form factor $F_s$, by contrast, depends only on the magnitudes $\{k_i,s\}$ and encodes the radial (\enquote{collider}) dynamics. We show below that the same separation holds for the sum of the three channels. See ref.~\cite{Qin:2025xct} for the parity-even contribution, which we do not consider here.

\paragraph{Physical comments.} The dynamical content of $F_s$ is controlled by a single complex exponential, $e^{\i\cs K_T \tau_c}=\exp(-\frac{K_T}{s}\sqrt{\alpha_m^2-\alpha_\kappa^2})\exp(-\i\alpha_\kappa \frac{K_T}{s})$, written in terms of $\alpha_m\equiv \cs m/H$ and $\alpha_\kappa \equiv \cs \kappa/H\leq \alpha_m$. We observe that:
\begin{itemize}
    \item The \textit{real} part of the exponent attenuates the signal exponentially as the exchanged momentum $s$ is taken soft, $\O(e^{-\cs m/H})$ rather than the standard Boltzmann suppression $\O(e^{-\pi m/H})$ of a unit-sound-speed collider --- the parametric enhancement that makes the signal potentially observable. Competing with the power-law growth of the prefactor in the collapsed regime, the exponential produces a peak in mildly collapsed configurations, the {\it low-speed-collider resonance}. On the symmetric \enquote{kite} configuration, in which $k_1=k_3\equiv k$ with $\k_1,\k_3\perp\bm{s}$ ($k_{1\parallel} = k_{3\parallel}=0$ in eq.~\eqref{eq:kin} below), so that momentum conservation fixes $k_2=k_4=\sqrt{s^2+k^2}$, we find that it lies at
    \begin{equation}
    \label{eq: low-speed collider}
        \frac{k}{s} \simeq \frac{1}{\sqrt{\alpha_m^2-\alpha_\kappa^2}} \,,
    \end{equation}
    controlled jointly by $m/H, \kappa/H$ and $\cs$. Beyond it, the signal is exponentially damped to zero deep in the collapsed limit $s\to0$.
    
    \item The \textit{imaginary} part of the exponent produces a new class of oscillations, periodic in the momentum ratio $K_T/s$ rather than its logarithm unlike conventional collider oscillations, with a frequency set by $\alpha_\kappa$ alone, independent of the mass. These appear as a decaying train of secondary peaks and valleys beyond the main resonance, and are the more prominent the closer $\kappa$ is to $m$.
\end{itemize}

\begin{figure}[t]
  \centering
  \includegraphics[width=0.95\textwidth]{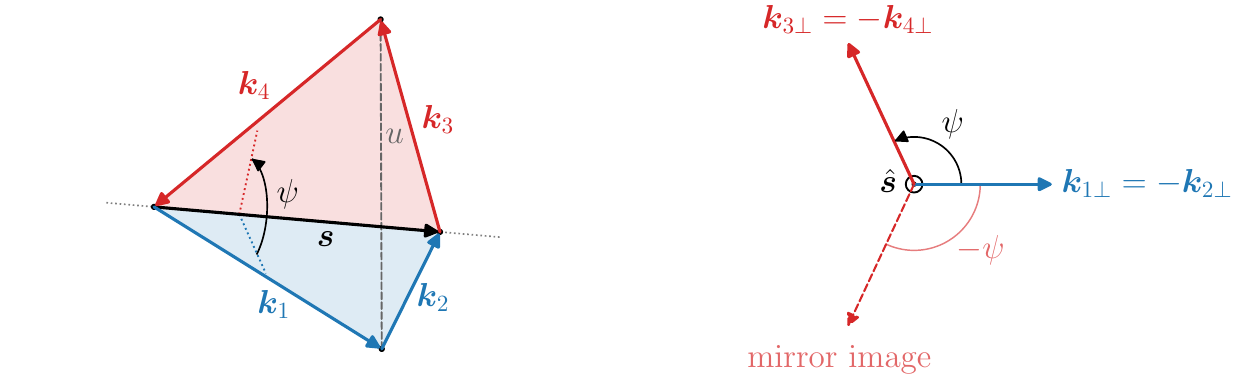}
  \caption{Kinematic configuration of the trispectrum. {\it Left}: The four momenta, drawn head to tail ($\sum_i\k_i=0$), form a tetrahedron whose
  $(\k_1,\k_2)$-face (blue) and $(\k_3,\k_4)$-face (red) share the diagonal
  $\bm{s}$ and are opened by the dihedral angle $\psi$. The dashed edge has length
  $\|\k_2+\k_3\|=u$, while $t=\|\k_1+\k_3\|$ is not an edge for this ordering of
  the momenta. {\it Right}: The same configuration seen along $\hat{\bm{s}}$ (pointing out of the page): $\psi$ is the angle between the transverse parts $\k_{1\perp}$ and $\k_{3\perp}$, and its mirror image corresponds to $\psi\to-\psi$.
  }
  \label{fig:tetrahedron}
\end{figure}

\paragraph{Kinematic parametrisation.} Up to an overall rotation, a configuration of four momenta with $\sum_i\k_i=0$ is a tetrahedron fixed by six numbers.
We use
\begin{equation}
  \big(k_1,\,k_2,\,k_3,\,k_4,\,s,\,\psi\big)\,,
\end{equation}
where $\psi\in[-\pi,\pi]$ is the signed dihedral angle between the $(\k_1,\k_2)$-face and the
$(\k_3,\k_4)$-face, which share the diagonal $\bm{s}$ (see figure~\ref{fig:tetrahedron}).
Choosing $\bm{s}=s\,\hat{\bm{z}}$ and the $(\k_1,\k_2)$-face as the $xz$-plane,
\begin{equation}
\begin{gathered}
  \k_1=\big(k_{1\perp},\,0,\,k_{1\parallel}\big),\qquad  \k_3=\big(k_{3\perp}\cos\psi,\,k_{3\perp}\sin\psi,\,k_{3\parallel}\big),\qquad
  \k_2=\bm{s}-\k_1,\qquad \k_4=-\bm{s}-\k_3,\\[2pt]
  k_{1\parallel}=\frac{s^2+k_1^2-k_2^2}{2s},\qquad k_{3\parallel}=\frac{k_4^2-k_3^2-s^2}{2s},\qquad
  k_{i\perp}=\sqrt{k_i^2-k_{i\parallel}^2}\,,
\end{gathered}
\label{eq:kin}
\end{equation}
so that $\psi$ is the angle between the transverse parts $\k_{1\perp}=-\k_{2\perp}$ and
$\k_{3\perp}=-\k_{4\perp}$, measured counter-clockwise when $\hat{\bm{s}}$ points towards the
observer. A configuration exists if and only if both faces close, $|k_1-k_2|\leq s\leq k_1+k_2$ and
$|k_3-k_4|\leq s\leq k_3+k_4$. The two other diagonals are then derived quantities:
\begin{equation}
  t^2=k_1^2+k_3^2+2\left(k_{1\parallel}k_{3\parallel}+k_{1\perp}k_{3\perp}\cos\psi\right),\qquad
  u^2=k_1^2+k_2^2+k_3^2+k_4^2-s^2-t^2\,.
\end{equation}
Planar configurations correspond to $\psi=0,\pm\pi$, and a configuration and its mirror image are related by $\psi\to-\psi$ at
fixed momentum magnitudes. Regular configurations have all six independent momentum magnitudes of comparable size, while the collapsed limit of the $s$-channel corresponds to $s\ll k_i$, which requires $k_1\simeq k_2$ and $k_3\simeq k_4$.

\begin{figure}[t]
    \centering
    \includegraphics[width=\textwidth]{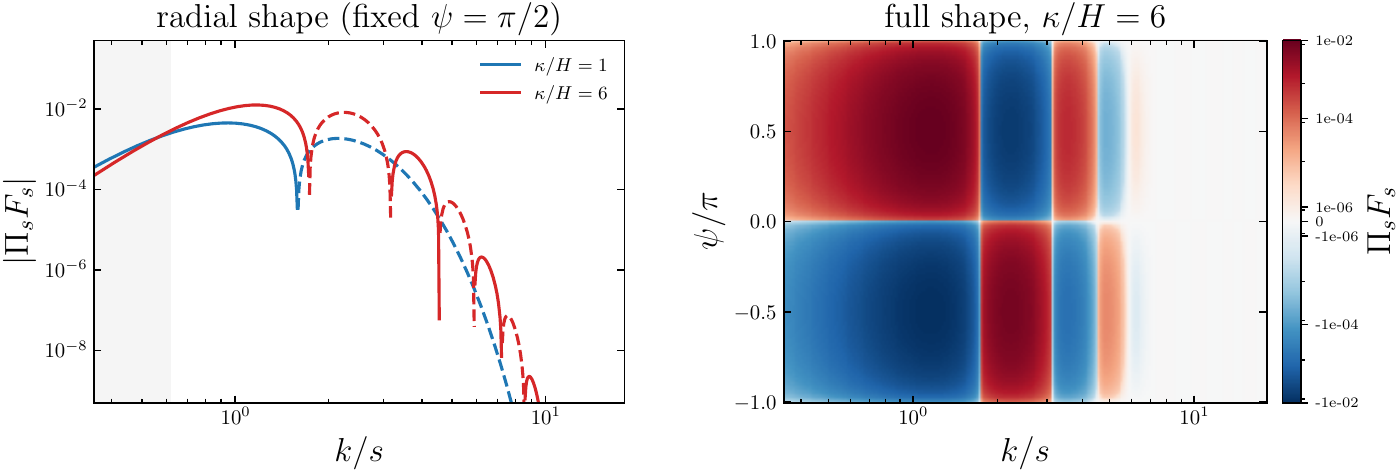}
    \caption{The $s$-channel parity-odd shape function on the symmetric kite configuration, $k_1=k_3\equiv k$ and $k_2=k_4=\sqrt{s^2+k^2}$, for $\cs=0.1$. {\it Left}: Radial dependence $|\Pi_sF_s|$ as a function of $k/s$ at fixed $\psi=\pi/2$, for $m/H=10$ and $\kappa/H=(1, 6)$. The solid and dashed lines show positive and negative values, respectively, and the shaded grey region denotes regular tetrahedron configurations. {\it Right}: Combined shape $\Pi_s F_s$ in the $(k/s, \psi)$ plane for $m/H=10$ and $\kappa/H=6$, on a symmetric-logarithmic colour scale. The angular dependence factorises as $\sin\psi$.}
    \label{fig: primordial template}
\end{figure}

\paragraph{$s$-channel shape on the kite.}
To visualise the $s$-channel it is convenient to restrict to the symmetric kite configuration. This slice cleanly separates the two pieces of the $s$-channel: the kinematic prefactor factorises exactly, $\Pi_s=s\,k^6\sin\psi$, so that its entire angular/chirality dependence sits in $\sin\psi$, while $F_s(k,s)$  depends only on the ratio $k/s$. Two variables therefore suffice to display the $s$-channel shape: (i)~$k/s$, which interpolates between a generic, regular tetrahedron at $k/s=\mathcal O(1)$ and the collapsed limit $k/s\to\infty$, and (ii)~$\psi$, which controls the degree of chirality, from a coplanar, parity-blind tetrahedron at $\psi=0,\pm\pi$ to a maximally chiral one at $\psi=\pm\pi/2$. Figure~\ref{fig: primordial template} shows the resulting shape. The left panel fixes $\psi=\pi/2$ and shows $|\Pi_sF_s|$ (solid/dashed for positive/negative values) as a function of $k/s$, for two choices of $\kappa/H$ at fixed $m/H=10$ and $c_{\rm s}=0.1$. Starting from a regular configuration (shaded area), the signal rises to the low-speed-collider resonance of eq.~\eqref{eq: low-speed collider}. Then it decays into the collapsed limit through the oscillatory tail described above, which becomes more pronounced the closer $\kappa$ is to $m$. Eventually, the signal vanishes. The
right panel combines the radial and angular dependencies into the two-dimensional $s$-channel shape. On this slice the crossed channels are
special: the $t$-channel vanishes identically, $F_t\propto(k_1-k_3)(k_2-k_4)=0$, and $\Pi_u\propto(\k_1\cdot\k_4)(\k_2\cdot\k_3)\propto\sin\psi\cos^2\psi$ vanishes at $\psi=\pi/2$. The left panel is therefore the full template $\mathcal T_{-}$, whereas the right panel shows the $s$-channel alone.

\begin{figure}[t]
  \centering
  \includegraphics[width=\textwidth]{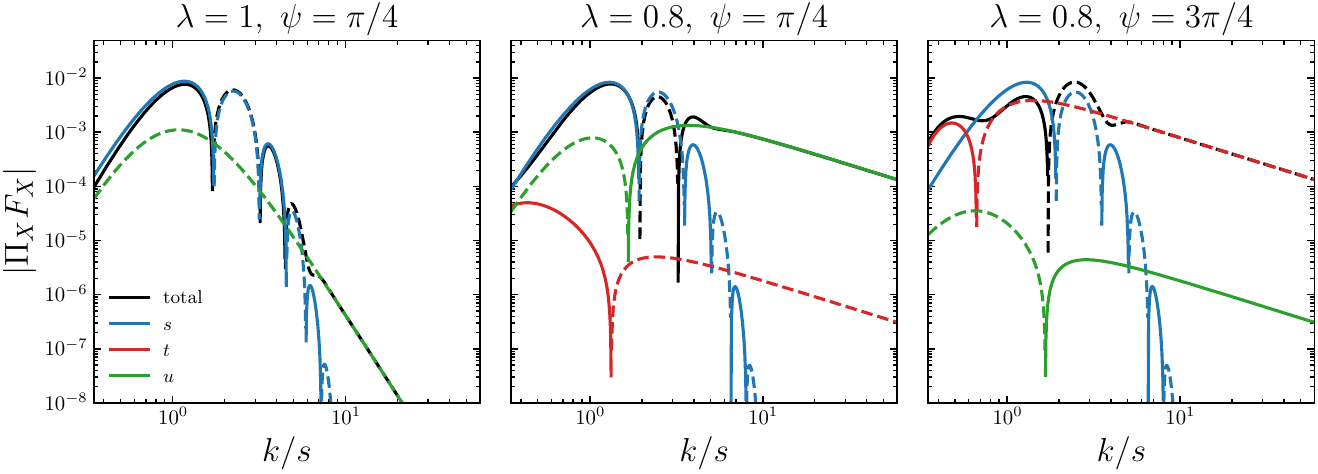}
  \caption{Channel decomposition of the full parity-odd template, $|\Pi_XF_X|$ for $X=s$ (blue), $t$ (red), $u$ (green) and
  their sum (black), along the family $k_1=k$, $k_3=\lambda k$, $\k_1,\k_3\perp\bm{s}$, from
  regular ($k/s\lesssim1$) to collapsed ($k/s\gg1$) configurations, for $c_{\rm s}=0.1$, $m/H=10$ and $\kappa/H=6$. The
  solid and dashed lines show positive and negative values, respectively. For $\lambda=1$ the $t$-channel vanishes identically. Beyond the $s$-channel
  resonance the crossed channels dominate and give a power-law tail.}
  \label{fig:fullchannels}
\end{figure}

\paragraph{Full template.}
Two structural properties of the primordial trispectrum follow directly from the sum of the three channels given in eq.~\eqref{eq:TPO}.
First, the three triple products are the same pseudoscalar, $\bm{s}\cdot(\k_1\times\k_3)=-\mathcal V$
and $\bm{t}\cdot(\k_1\times\k_2)=\bm{u}\cdot(\k_1\times\k_3)=\mathcal V$,
with $\mathcal V\equiv\k_1\cdot(\k_2\times\k_3)=-s\,k_{1\perp}k_{3\perp}\sin\psi$, which is six times
the oriented volume of the tetrahedron, so that
\begin{equation}
  \mathcal T_{-}=\mathcal A_{-}\,\mathcal V\,\Big[-(\k_1\cdot\k_2)(\k_3\cdot\k_4)\,F_s
  +(\k_1\cdot\k_3)(\k_2\cdot\k_4)\,F_t
  +(\k_1\cdot\k_4)(\k_2\cdot\k_3)\,F_u\Big],
  \label{eq:TPO_full}
\end{equation}
where all scalar products are functions of the six lengths only, e.g.\ $\k_1\cdot\k_2=(s^2-k_1^2-k_2^2)/2$.
The whole chirality of the signal sits in a single factor $\mathcal{V}$, while the terms inside the bracket are parity even. 
Since $t$ and $u$ depend on $\cos\psi$, the angular profile of the full template is $\sin\psi\times g(\cos\psi)$: it still vanishes for planar tetrahedra and flips sign under a mirror reflection, but it is no longer a pure $\sin\psi$. 

Second, each channel carries the factor $(k_a-k_b)(k_c-k_d)$ of the pairs meeting at its two vertices. Its origin is the vertex itself: only the transverse components of $\sigma_i$ feel the helical chemical potential, and since $\k_{2\perp}=-\k_{1\perp}$ with respect to the exchanged momentum, the two Goldstone legs enter through their antisymmetric combination, which vanishes for legs of equal energy. As a result, the {\it full template vanishes whenever three of the four magnitudes coincide}, and in particular for every configuration with equal external magnitudes, whatever $s$, $t$ and $u$. For $k_i=\bar k(1+\epsilon\,\delta_i)$ it scales as $\epsilon^2$, and around the regular configuration $s=t=u=2\bar k/\sqrt3$ the three $\mathcal O(\epsilon^2)$ channel contributions cancel exactly, by virtue of $(\delta_1-\delta_2)(\delta_3-\delta_4)=(\delta_1-\delta_3)(\delta_2-\delta_4) + (\delta_1-\delta_4)(\delta_3-\delta_2)$, leaving $\mathcal T_{-}=\mathcal O(\epsilon^4)$. Equilateral-type configurations are therefore strongly disfavoured for this signal.

To follow the shape from regular to collapsed configurations, we generalise the kite to $k_1=k$, $k_3=\lambda k$ with
$\k_1,\k_3\perp\bm{s}$, so that $k_2=\sqrt{k^2+s^2}$ and $k_4=\sqrt{\lambda^2k^2+s^2}$
($\lambda=1$ is the kite of figure~\ref{fig: primordial template}; for $\lambda\neq1$ all three channels contribute). Figure~\ref{fig:fullchannels} shows the channel decomposition. In regular configurations, $k/s\lesssim1$, the three channels are comparable and the one with the softest diagonal dominates (right panel, where $\psi=3\pi/4$ makes $t\simeq0.7\,k$). In mildly collapsed configurations the $s$-channel low-speed-collider resonance of eq.~\eqref{eq: low-speed collider} and its oscillations in $K_T/s$ dominate, as for the $s$-channel alone. Deep in the collapsed regime, however, the picture changes qualitatively: the $s$-channel is exponentially suppressed while the crossed channels exchange a hard momentum, $t,u=\mathcal O(k)$, and are not. The full template then decays only as a power law, set by the flattening of the tetrahedron, $\mathcal V\propto s$. Generically this gives
$\mathcal T_{-}\propto s/k$, and on the symmetric kite, where in addition $(k_1-k_4)(k_3-k_2)\simeq s^4/4k^2$, it gives
$\mathcal T_{-}\propto(s/k)^5$. Which crossed channel takes over is decided by the twist: the $u$-channel when the two faces
fold onto each other ($\psi\to0$, soft $u$) and the $t$-channel when they unfold ($\psi\to\pm\pi$, soft $t$), where each develops its own resonance and oscillations. 

The low-speed-collider peak in mildly collapsed configurations remains the dominant feature of the primordial signal, but the collapsed limit of the full template is populated by a power-law tail rather than being exponentially suppressed, and this tail should be kept when the template is evolved nonlinearly in section~\ref{sec: parity-violating matter trispectrum}.

\begin{figure}[t]
  \centering
  \includegraphics[width=\textwidth]{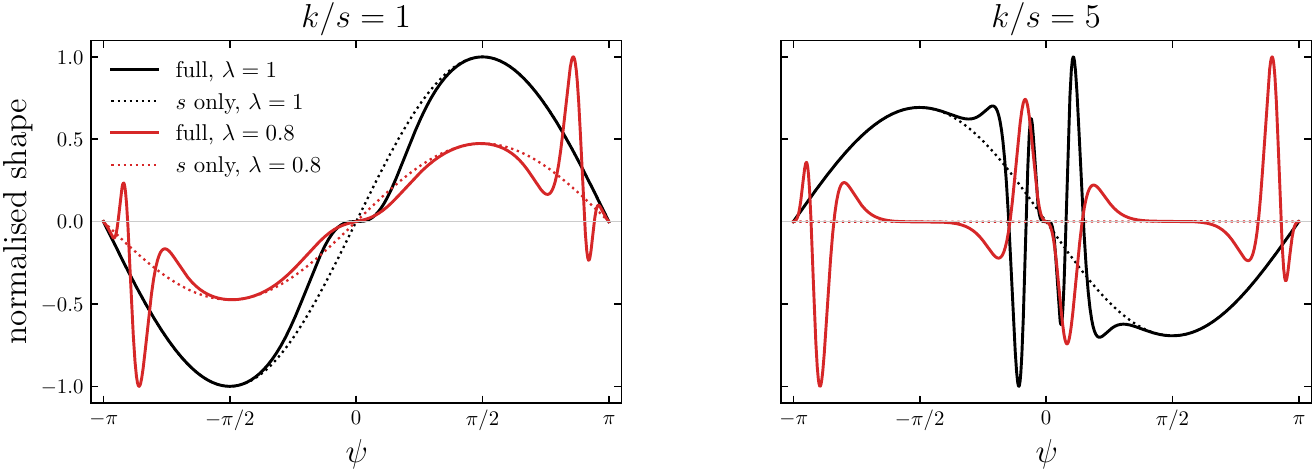}
  \caption{Angular dependence of the full template along the family $k_1=k$, $k_3=\lambda k$,
  $\k_1,\k_3\perp\bm{s}$. We show the shape at $k/s=1$ (\textit{left}) and $k/s=5$ (\textit{right}), for $\lambda=1$ (black) and
  $\lambda=0.8$ (red), each normalised to its maximum, with $c_{\rm s}=0.1$, $m/H=10$ and $\kappa/H=6$. Dotted lines show the
  $s$-channel alone, exactly $\propto\sin\psi$ on this family, with the same normalisation as the corresponding full template
  (at $k/s=5$ it is invisible for $\lambda=0.8$). The full template remains odd in $\psi$, but
  its maximum follows the softest diagonal: $u$ as $\psi\to0$ and $t$ as $\psi\to\pm\pi$.}
  \label{fig:fullangular}
\end{figure}
\begin{figure}
  \centering
  \includegraphics[width=\textwidth]{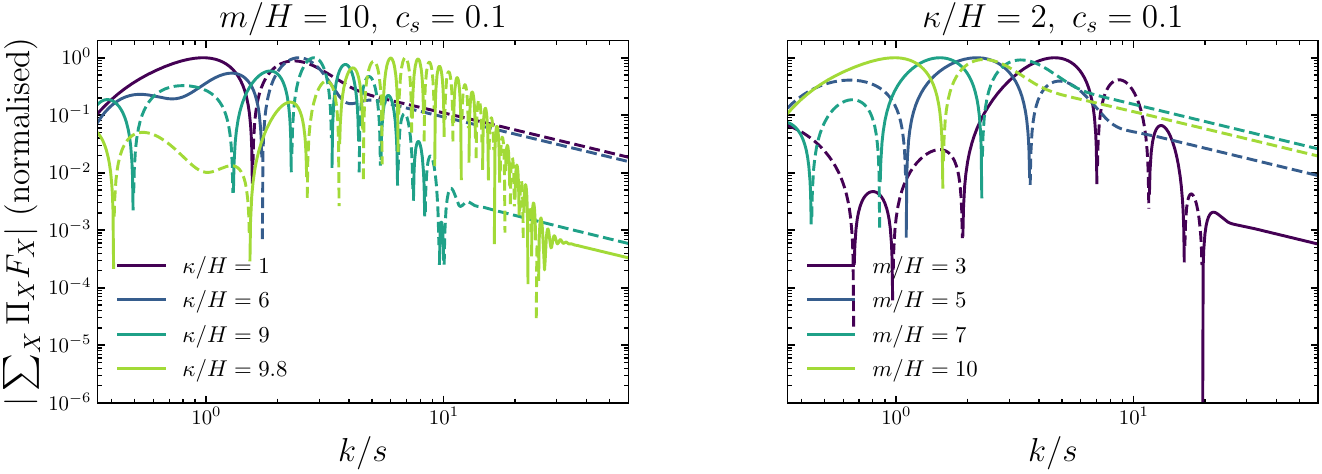}
  \caption{Full template along the family $k_1=k$, $k_3=0.8\,k$, $\k_1,\k_3\perp\bm{s}$, at
  $\psi=3\pi/4$, normalised to its maximum, for $c_{\rm s}=0.1$. The solid and dashed lines show positive and negative values, respectively. {\it Left}:
  $\kappa/H=1,6,9,9.8$ at $m/H=10$. {\it Right}: $m/H=3,5,7,10$ at $\kappa/H=2$. The resonance moves to more collapsed
  configurations as $\sqrt{\alpha_m^2-\alpha_\kappa^2}$ decreases, the oscillations beyond it have period $2\pi/\alpha_\kappa$
  in $K_T/s$, and all curves end on the crossed-channel tail $\propto s/k$.}
  \label{fig:fullparams}
\end{figure}

The angular dependence of the full template is shown in figure~\ref{fig:fullangular}. On the family above, the $s$-channel alone
is exactly $\propto\sin\psi$ for any $\lambda$, so every deviation from $\sin\psi$ is due to the crossed channels, whose
diagonals depend on the twist, $t=k\sqrt{1+\lambda^2+2\lambda\cos\psi}$ and $u=\sqrt{s^2+k^2(1+\lambda^2-2\lambda\cos\psi)}$.
Near the regular configuration ($k/s=1$, left panel) the symmetric kite keeps its maximum at $\psi=\pm\pi/2$, where the
$u$-channel vanishes, but the profile is flattened around the coplanar configuration $\psi=0$, where the $u$-channel partially
cancels the $s$-channel. For $\lambda=0.8$ the diagonal $t$ becomes soft as $\psi\to\pm\pi$, down to $t=(1-\lambda)k$, and the
$t$-channel develops its own low-speed-collider resonance and $K_T/t$ oscillations there. Past the $s$-channel resonance ($k/s=5$, right panel) the crossed channels shape the profile. On the symmetric kite, where their vertex factor $(k_1-k_4)(k_3-k_2)\simeq s^4/4k^2$ is small, the $u$- and $s$-channels are comparable. For $\lambda=0.8$ the crossed channels exceed the $s$-channel by more than two orders of magnitude. The template remains odd in $\psi$ and vanishes for coplanar configurations, but the maximally twisted configuration $\psi=\pm\pi/2$ is in general not where the signal is largest: the angular profile follows the softest diagonal, i.e.~the resonance of whichever channel is mildly collapsed.

Figure~\ref{fig:fullparams} shows how the full template depends on the mass and on the chemical potential, along the
$\lambda=0.8$, $\psi=3\pi/4$ path and within the low-speed-collider regime, $m\leq H/c_{\rm s}$ and $\kappa\leq m$. The
$s$-channel resonance sits at $k/s\approx(\alpha_m^2-\alpha_\kappa^2)^{-1/2}$, in line with
eq.~\eqref{eq: low-speed collider}. Raising the chemical potential towards the mass (left panel) or lowering the mass (right panel)
weakens the exponential suppression $\exp\left(-\sqrt{\alpha_m^2-\alpha_\kappa^2}\,K_T/s\right)$ and pushes the resonance to more collapsed
configurations, from $k/s\simeq1$ for $\sqrt{\alpha_m^2-\alpha_\kappa^2}\simeq1$ to $k/s\simeq5$ for $m/H=10$, $\kappa/H=9.8$.
Beyond the resonance, the oscillations in $K_T/s$ have period $2\pi/\alpha_\kappa$, independent of the mass, so the decaying
train of secondary peaks becomes denser and extends further into the collapsed regime as $\kappa\to m$. However, at fixed
$\kappa$ the mass only sets the position of the resonance and the damping rate. Deep in the collapsed regime all curves end on
the crossed-channel tail $\propto s/k$.

\section{Parity-odd matter trispectrum}
\label{sec: parity-violating matter trispectrum}
In this section, we review the nonlinear evolution of the matter density field in standard Eulerian perturbation theory (SPT)\footnote{For a more detailed review see ref.~\cite{Bernardeau_2002}.} and summarise the 1-loop contributions to the parity-odd matter trispectrum derived in ref.~\cite{Azyzy:2025zif}. These expressions allow us to evolve the primordial collider signal introduced in the previous section to the mildly nonlinear scales probed by the LSS.

\subsection{Standard Eulerian perturbation theory}
\label{subsec: spt}
On scales larger than the baryonic Jeans scale, but smaller than the Hubble radius, where baryons and cold dark matter can be approximated as a single pressureless fluid and general relativistic effects can be neglected \cite{Peebles:1980yev}, the evolution of the matter density contrast 
\begin{equation}
    \delta_{\mathrm{m}}(\bm{x},\tau) = \frac{\rho_{\mathrm{m}}(\bm{x},\tau) - \bar{\rho}_{\mathrm{m}}(\tau)}{\bar{\rho}_{\mathrm{m}}(\tau)} \, ,
\end{equation}
is governed by the continuity, Euler, and Poisson equations:

\begin{align}
    &\delta^\prime _{\mathrm{m}} + \bm{\nabla} \cdot [(1 + \delta_{\mathrm{m}} ) \, \bm{v}]
    = 0 \,, \label{eq:Continuity}
    \\
    &\bm{v}^\prime + ( \bm{v} \cdot \bm{\nabla} ) \, \bm{v} + \mathcal{H} \, \bm{v}
    = -\bm{\nabla}\Phi \,, 
    \\
    &\nabla^2 \Phi = 4 \pi G a^2 \bar{\rho}_{\mathrm{m}} \delta_{\mathrm{m}} \,. \label{eq:Poisson}
\end{align}
Here, $\rho_{\mathrm{m}}(\bm{x},\tau)$ is the total matter density field, $\bar{\rho}_{\mathrm{m}}(\tau)$ its spatial average, $\bm{x}$ the comoving coordinates, $\bm{\nabla}$ the gradient with respect to $\bm{x}$, $\Phi$ the Newtonian gravitational potential, $\bm{v}$ the peculiar velocity, $a$ the scale factor, and $\mathcal{H}=[\ln(a)]^\prime$ denotes the conformal Hubble parameter. For clarity, both the spatial and temporal dependencies are omitted in eqs.~\eqref{eq:Continuity}--\eqref{eq:Poisson}. 

In SPT, the matter density contrast is expanded in powers of the linear density field; thus, we write in Fourier space
\begin{equation}
    \delta_{\mathrm{m}}(\k,\tau) = \sum_{n \in \mathbb{N}} \delta_{\mathrm{m}}^{(n)}(\k, \tau)\,.
\end{equation}
In the Einstein--de Sitter (EdS) approximation, each perturbative order can be approximated as \cite{Goroff:1986ep, Bernardeau_2002}
\begin{align}
    \delta_{\mathrm{m}}^{(n)}(\k,\tau) &\simeq D^n(\tau)  \delta_{\mathrm{m}}^{(n)}(\k)
    \\
    &= D^n(\tau) \int_{\k_1, \ldots, \k_n} 
            (2 \pi)^3 \delta_{\mathrm{D}}^{(3)}(\k-\k_{12 \cdots n}) 
            F_n ^{(\mathrm{s})}(\k_1, \ldots , \k_n)
            \delta_{\mathrm{m}} ^{(1)}(\k_1) \cdots \delta_{\mathrm{m}} ^{(1)}(\k_n) \,, 
\end{align}
where $D(\tau)$ is the linear growth factor, and $F_n^{(\mathrm{s})}$ denotes the symmetric kernel of SPT. 

The linear matter density contrast is related to the primordial curvature perturbation $\zeta$ through
\begin{align} 
    \delta^{(1)}_{\mathrm{m}}(\k, \tau) = D(\tau) \mathcal{M}(k) \zeta_{\k} \,,
    \label{eq:DensityTransferRelation}
\end{align}
with $\mathcal{M}$ given by
\begin{equation}
    \mathcal{M}(k) \equiv \frac{2}{5} \frac{k^2 \mathscr{T}(k)}{H^2_0 \Omega_{\mathrm{m}}} \,.
\end{equation}
Here $\mathscr T(k)$ is the linear matter transfer function, $H_0$ is the present Hubble parameter, and $\Omega_{\mathrm m}$ is the matter density parameter.

\subsection{Nonlinear parity-odd matter trispectrum}
\label{subsec: parity-odd matter trispec}

The scalar matter trispectrum is the lowest-order correlation function that can directly probe parity violation in a statistically homogeneous and isotropic density field \cite{Shiraishi_2016,Cahn:2021ltp}. We define its parity-even and parity-odd parts by
\begin{align}
    \left\langle
    \prod_{a=1}^{4}
    \delta_{\mathrm{m}}(\k_a,\tau)
    \right\rangle_{\!c}
     =
    (2\pi)^3
    \delta_{\mathrm D}^{(3)}
    (\k_{1234})
    \left[
       T_{\mathrm m,+}(\{\k_i\},\tau)
       +\i \, T_{\mathrm m,-}(\{\k_i\},\tau)
    \right]\,.
\end{align}
Expanding the matter density field to third order
in SPT gives \cite{Azyzy:2025zif}
\begin{equation}
\begin{aligned} \label{eq:TmSPT}
     T_{\mathrm{m}, -}^{\mathrm{SPT}}( \{\k_i\} , \tau) &= D^4(\tau) \ T_{\mathrm{m}, -}^{1111}(\{\k_i\}) \\
     &\hspace{1em} + D^5(\tau) \ (T_{\mathrm{m}, -}^{1112}(\{\k_i\}) + \text{3 perm.}) \\
     &\hspace{1em} +  D^6(\tau) \ (T_{\mathrm{m}, -}^{1113}(\{\k_i\}) + \text{3 perm.}) \\
     &\hspace{1em} + D^6(\tau) \ (T_{\mathrm{m}, -}^{1122}(\{\k_i\}) + \text{5 perm.}) \\
     &\hspace{1em} + \mathcal{O}( (\delta_{\mathrm{m}}^{(1)})^7 ) \,,
\end{aligned}
\end{equation}
where the superscripts $a,b,c,d \in \{1,2,3\}$ in $T_{\mathrm{m}, -}^{abcd}$ indicate the perturbative order of the four density fields $\delta_{\mathrm{m}}^{(n)}$, while \enquote{perm.} denotes permutations in $(a,b,c,d)$.

At linear order, the parity-odd matter trispectrum follows directly from the imaginary part of the primordial trispectrum, $T_{\zeta,-} = \Im[T_{\zeta}]$,
\begin{equation}
    T_{\mathrm{m}, -}^{1111}(\{\k_i\}) = \mathcal{M}(k_1) \mathcal{M}(k_2) \mathcal{M}(k_3) \mathcal{M}(k_4) T_{\zeta, -}(\{\k_i\})\,.
\end{equation}

The nonlinear contributions to the parity-odd matter trispectrum
were derived in ref.~\cite{Azyzy:2025zif} and are given by
\begin{subequations}
\label{eq:TmNonlinear}
\begin{align}
    &T_{\mathrm{m},-}^{1112}(\{\k_i\})
    =
    \int_{\q}
    F_2^{(\mathrm{s})}(\q,\k_4-\q)\,
    Q_{\mathrm{m},-}^{11111}
    (\k_1,\k_2,\k_3,\q,\k_4-\q)\,,
    \label{eq:Tm1112}
    \\[0.8em] 
    &T_{\mathrm{m},-}^{1113,\mathrm{I}}(\{\k_i\})
    = T_{\mathrm{m},-}^{1111}(\{\k_i\})
    \frac{P_{\mathrm{m}}^{13}(k_4)}
         {P_{\mathrm{m}}^{11}(k_4)}\,,
    \label{eq:Tm1113I}
    \\[0.8em]
    &T_{\mathrm{m},-}^{1113,\mathrm{II}}(\{\k_i\})
    =
    3P_{\mathrm{m}}^{11}(k_1)
    \int_{\q}
    F_3^{(\mathrm{s})}
    (\q,-\k_1,\k_{14}-\q)
    T_{\mathrm{m},-}^{1111}
    (\k_2,\k_3,\q,\k_{14}-\q)
    \notag\\
    &\hspace{6.9em}+
    (\k_1\leftrightarrow\k_2)
    +(\k_1\leftrightarrow\k_3)\,,
    \label{eq:Tm1113II}
    \\[0.8em]
    &T_{\mathrm{m},-}^{1122}(\{\k_i\})
    =
    4\int_{\q}
    F_2^{(\mathrm{s})}(\k_3-\q,\q)
    F_2^{(\mathrm{s})}(\k_4+\q,-\q)
    P_{\mathrm{m}}^{11}(q)
    T_{\mathrm{m},-}^{1111}
    (\k_1,\k_2,\k_3-\q,\k_4+\q) \,,
    \label{eq:Tm1122I}
\end{align}
\end{subequations}
where $Q_{\mathrm{m},-}^{11111}$ denotes the linear
parity-odd matter 5-point function in Fourier space.
Since the primordial parity-odd 5-point function requires an additional interaction vertex, it is suppressed relative to the trispectrum by the small couplings bounded in eq.~\eqref{eq: perturbativity bounds}; its contribution $T^{1112}_{\mathrm{m},-}$ is therefore parametrically smaller than the gravitational corrections $T^{1113}_{\mathrm{m},-}$ and $T^{1122}_{\mathrm{m},-}$, and we omit it.

The linear matter power spectrum $P_{\mathrm{m}}^{11}$ and the $P_{\mathrm{m}}^{13}$ contribution
to its 1-loop correction are given by
\cite{Bernardeau_2002}
\begin{align}
    &P_{\mathrm{m}}^{11}(k) = \mathcal{M}^2(k) P_{\zeta}(k) \,, \label{eq:LinMatPower}
    \\
    &P_{\mathrm{m}}^{13}(k) = 3 P_{\mathrm{m}}^{11}(k) \int_{\q}  F_3^{(\mathrm{s})}(\k,\q, -\q)  P_{\mathrm{m}}^{11}(q) \,.
\end{align}
The symmetrised SPT kernels $F_n^{(\mathrm{s})}$ and $G_n^{(\mathrm{s})}$ describe the perturbative evolution of the matter density contrast and velocity divergence, respectively. The kernels needed at 1-loop order are~\cite{Bernardeau_2002}
\begin{equation}
    \begin{aligned}
    F_2^{(\mathrm{s})} (\k_1, \k_2) 
    &= \frac{5}{7} + \frac{2}{7} \frac{(\k_1 \cdot \k_2)^2}{k_1^2 k_2^2} + \frac{\k_1 \cdot \k_2}{2} 
    \left( \frac{1}{k_1^2} + \frac{1}{k_2^2} \right) \,,
    \\
    G_2^{(\mathrm{s})} (\k_1, \k_2) 
    &= \frac{3}{7} + \frac{4}{7} \frac{(\k_1 \cdot \k_2)^2}{k_1^2 k_2^2} + \frac{\k_1 \cdot \k_2}{2} 
    \left( \frac{1}{k_1^2} + \frac{1}{k_2^2} \right) \,,
    \\
    F_3^{(\mathrm{s})} (\k_1, \k_2, \k_3) 
    &= \frac{2 k_{123}^2 }{54} 
    \left[ \frac{\k_1 \cdot \k_{23}}{k_1^2 k_{23}^2} G_2^{(\mathrm{s})} (\k_2, \k_3) + \text{(2 cyclic)} \right] \\
    &+ \frac{7}{54} \k_{123} \cdot \left[ \frac{\k_{12}}{k_{12}^2} G_2^{(\mathrm{s})} (\k_1, \k_2) + \text{(2 cyclic)} \right] \\
    &+ \frac{7}{54}  \k_{123} \cdot \left[ \frac{\k_1}{k_1^2}  F_2^{(\mathrm{s})} (\k_2, \k_3) + \text{(2 cyclic)}\right] \,.
    \end{aligned}
\end{equation}
To account for the effects of unresolved short-scale modes, we use the framework of EFTofLSS \cite{Baumann_2012,Carrasco_2012}. The leading counterterm for the parity-odd matter trispectrum is \cite{Azyzy:2025zif}
\begin{equation}
    T_{\mathrm{m},-}^{\mathrm{EFT}} = T_{\mathrm{m},-}^{\mathrm{SPT}} - D^4(\tau)\ c_{\mathrm{s, EFT}}^2(\tau) \ (k_1^2 + k_2^2 + k_3^2 + k_4^2)\ T_{\mathrm{m},-}^{1111} \,,
\end{equation}
where $c_{\mathrm{s,EFT}}^2$ is the effective sound-speed coefficient, which is distinct from the scalar sound speed $c_{\mathrm{s}}$ during inflation. The form of this counterterm follows from the UV analysis of ref.~\cite{Azyzy:2025zif}. The leading UV contributions from the non-factorisable 1-loop terms vanish due to the parity-odd momentum structure, while the remaining contribution is proportional to $(k_1^2+k_2^2+k_3^2+k_4^2)T_{\mathrm{m},-}^{1111}$. It can therefore be renormalised by the same leading effective sound-speed coefficient that appears in the matter power spectrum. Here we neglect additional counterterms associated with higher-order primordial correlations.

\section{Results}
\label{sec:results}

In this section, we apply the 1-loop expressions reviewed in section~\ref{sec: parity-violating matter trispectrum} to the primordial parity-odd trispectrum in eqs.~\eqref{eq:template}--\eqref{eq:template-expression}. Throughout this section, we fix the scalar sound speed to $c_{\mathrm{s}}=0.1$ and the interaction scale to $\Lambda_2/H=30$. We first identify the momentum configuration that maximises the primordial Gaussian signal-to-noise ratio (SNR), before investigating the nonlinear evolution of the trispectrum and the characteristic cosmological collider resonance and oscillations.

\subsection{Peak configuration}
\label{subsec: peakconfiguration}
We numerically maximise the SNR of the primordial trispectrum template in eqs.~\eqref{eq:template}--\eqref{eq:template-expression}, defined for a single momentum configuration as
\begin{equation}
    \mathrm{SNR} \propto \frac{|T_{\zeta,-}(\{\k_i\})|}{\sqrt{N_{\mathcal{S}} \prod_{i=1}^{4}P_\zeta(k_i)}}\,,
    \label{eq:SNR}
\end{equation}
where a Gaussian covariance matrix is used in the denominator. Here, $N_{\mathcal{S}}$ is the symmetry factor accounting for equal external momentum bins. It takes the values $1$, $2$, $4$, $6$, or $24$ for distinct momenta, one equal pair, two equal pairs, three equal momenta, or four equal momenta, respectively. 

We optimise over the five independent momentum magnitudes $(k_2,k_3,k_4,k_{12},k_{23})/k_1$, where $k_1$ is the smallest external momentum and $1\leq k_i/k_1 \leq3000$ for $i=2,3,4$. The internal momenta are restricted by the kinematic and geometric constraints of the momentum tetrahedron. For numerical stability, we minimise $-\log(\mathrm{SNR}^2)$, which is equivalent to maximising the absolute SNR. We adopt the parameters $\cs=0.1$, $m/H=10$, $\kappa/H=9.8$, and $\Lambda_2/H=30$.

The maximum occurs in a mildly collapsed configuration
with $k_1=k_3=k$ and $k_2=k_4\simeq k$.
More precisely, we find 
\begin{equation}
\begin{aligned}
    k_1 = k_3 = k \,,\quad
    k_2 = k_4 \simeq 1.12\,k \,,\quad
    k_{12} \simeq 0.17\,k \,,\quad
    k_{23} \simeq 1.82\,k \,.
\end{aligned}
\label{eq:PeakConfiguration}
\end{equation}
The remaining diagonal momentum is fixed by momentum conservation,
\begin{equation}
    k_{13}^2
    =\sum_{i=1}^{4}k_i^2-k_{12}^2-k_{23}^2 \,.
\end{equation}
These six momentum magnitudes fully determine the tetrahedral geometry up to rotations and reflections. Since the magnitudes do not fix its orientation, we choose $\k_1\cdot(\k_2\times\k_3)>0$. The reflected configuration has identical momentum magnitudes but the opposite sign of the parity-odd trispectrum.

For comparison, the phenomenological parity-odd trispectrum introduced in ref.~\cite{coulton_2023} and studied in ref.~\cite{Azyzy:2025zif} is enhanced in the squeezed limit, where one external momentum becomes soft. The primordial Gaussian SNR of the massive-vector template considered here instead peaks in a mildly collapsed configuration, with a small but finite internal momentum.

The preferred mildly collapsed configuration reflects the low-speed-collider resonance of the primordial template. For our benchmark parameters, $\alpha_m =1$ and $\alpha_\kappa =0.98$, from eq.~\eqref{eq: low-speed collider}, we expect $k_{12}/k\simeq0.20$, in agreement with the numerical maximum $k_{12}/k\simeq0.17$. However, this estimate was derived for the $s$-channel in the symmetric kite configuration, whereas our optimisation includes all three exchange channels without imposing this restriction. The choice $\kappa/H=9.8$ enhances the signal by reducing the exponential suppression as $\kappa$ approaches $m$. Thus, the location and amplitude of the peak are particularly sensitive to the small difference between the mass and chemical potential, rather than the reduced sound speed alone (cf. figure~4 in ref.~\cite{Jazayeri:2023kji}). The precise location of the SNR maximum also depends on the full momentum dependence of the trispectrum and its Gaussian noise weighting.

\subsection{Numerical evaluation and nonlinear evolution}
\label{subsec:numerical_results}
We now apply the 1-loop EFTofLSS framework to the primordial parity-odd trispectrum introduced in section~\ref{sec:theory}. We first examine its nonlinear evolution in the mildly collapsed configuration identified in section~\ref{subsec: peakconfiguration}, together with a nearly equilateral configuration for comparison. For both, we adopt the benchmark parameters $m/H=10$ and $\kappa/H=9.8$.

\paragraph{Numerical setup.}
For the numerical evaluation, we adopt the cosmological parameters based on the likelihood combination TTTEEE+lowE+lensing+BAO from \textit{Planck} 2018 \cite{Planck:2018vyg} except for the scalar spectral index, which we set to $n_{\mathrm{s}}=1$ to remain consistent with the scale-invariant approximation underlying the primordial trispectrum template of ref.~\cite{Jazayeri:2023kji}.  We use the scalar amplitude $A_{\mathrm{s}} = 2.105 \times 10^{-9}$ at the pivot scale $k_{*}=0.05~\mathrm{Mpc}^{-1}$, $\Omega_\mathrm{b}=0.0489$ and $\Omega_{\mathrm{m}}=0.3111$, together with $h=0.6766$, where $H_0 = 100~h\,\mathrm{km}\,\mathrm{s}^{-1}\,\mathrm{Mpc}^{-1}$. The linear matter power spectrum $P_{\mathrm m}^{11}(k)$ is computed at redshift $z=0$ using the Boltzmann solver \texttt{CLASS} \cite{Blas:2011rf}, from which we obtain $\mathcal M(k)$ through eq.~\eqref{eq:LinMatPower}. We then evolve the matter trispectrum to $z=0.5$ using the linear growth factor.

The 1-loop contributions involve 3-dimensional integrals over the internal momentum $\bm q$, which we evaluate numerically in Cartesian coordinates using the adaptive Monte Carlo integrator \texttt{vegasmc} provided by the \texttt{MCIntegration.jl} package, version 0.4.2 \cite{MCIntegration}. We impose a cutoff $q_i\in[-20,20]~h\,\mathrm{Mpc}^{-1}$ on each Cartesian component and use $10^6$ evaluations per integral. To avoid numerical instabilities near soft momentum configurations, we exclude small regions of radius $10^{-4}~h\,\mathrm{Mpc}^{-1}$. The corresponding infrared (IR) limits ($q \ll k$) are either finite or cancel among the contributions, as discussed in ref.~\cite{Azyzy:2025zif}.

\paragraph{EFT counterterm.}
We determine the EFT counterterm $c_{\mathrm{s,EFT}}^2$ by minimising the squared fractional difference between the 1-loop EFT matter power spectrum,
\begin{equation}
    P_{\mathrm{m}}^{\mathrm{EFT}}(k)
    = P_{\mathrm{m}}^{11}(k)+2P_{\mathrm{m}}^{13}(k)+P_{\mathrm{m}}^{22}(k)
    -2c_{\mathrm{s,EFT}}^2 k^2 P_{\mathrm{m}}^{11}(k) \,,
\end{equation}
and the nonlinear Halofit prediction \cite{Takahashi_2012, Smith2003StableClustering} at $z=0.5$. Denoting the wavenumbers of the fitting grid by $\{k_j\}$, we minimise
\begin{equation}
    \chi^2 = \sum_{k_j \leq k_{\max}}
    \left[
    \frac{P_{\mathrm{m}}^{\mathrm{EFT}}(k_j)}
    {P_{\mathrm{m}}^{\mathrm{Halofit}}(k_j)}-1
    \right]^2 \,.
\end{equation}
Varying the fitting cutoff, we find that $c_{\mathrm{s,EFT}}^2$ remains approximately stable over
$0.3 \lesssim k_{\max} \lesssim 0.4~h\,\mathrm{Mpc}^{-1}$,
with fractional deviations below $2\%$. We therefore adopt $k_{\max}=0.4~h\,\mathrm{Mpc}^{-1}$, obtaining $c_{\mathrm{s,EFT}}^2\simeq 0.88~(\mathrm{Mpc}/h)^2$. We further verify that the refitted EFT power spectrum is insensitive to variations of the loop momentum cutoff over $10$--$40~h\,\mathrm{Mpc}^{-1}$. Although the fitted coefficient is stable under variations of $k_{\max}$, this does not account for systematic uncertainties in the Halofit prediction, which has an accuracy of a few per cent on the scales considered~\cite{Takahashi_2012}. We therefore use the fitted coefficient as a fiducial value for studying the nonlinear evolution of the parity-odd trispectrum.

\begin{figure}[t]
    \centering
    \includegraphics[width=\textwidth]{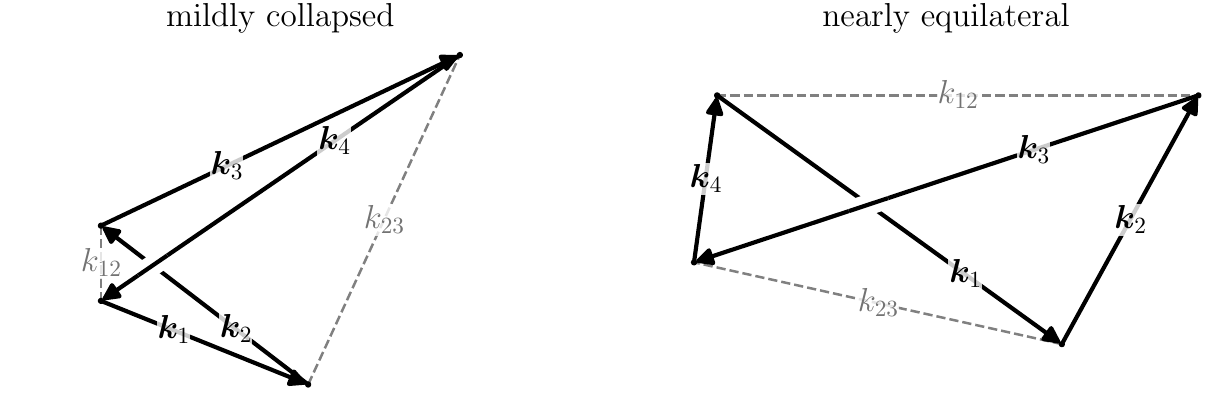}
    \caption{The two configurations drawn with $\k_1 \cdot (\k_2\times \k_3)>0$. {\it Left}: the mildly collapsed configuration [eq.~\eqref{eq:PeakConfiguration}], which maximises the primordial SNR. {\it Right}: the nearly equilateral configuration [eq.~\eqref{eq:ComparisonConfiguration}]. The momenta are drawn head to tail, and the dashed lines show the diagonals $k_{12}$ and $k_{23}$.}
    \label{fig:Tetrahedra}
\end{figure}

\paragraph{Momentum configurations.}
We first evaluate the nonlinear parity-odd matter trispectrum for the mildly collapsed configuration identified in eq.~\eqref{eq:PeakConfiguration}. The corresponding momentum tetrahedron is illustrated in the left panel of figure~\ref{fig:Tetrahedra}. For comparison, we also consider a second configuration with
\begin{equation}
    \begin{aligned}
    k_1=k_2=k_{12}=k_{23}=k \,,\qquad
    k_3=k_4=1.5\,k \,.
    \end{aligned}
    \label{eq:ComparisonConfiguration}
\end{equation}
Notice that the $s$-channel vanishes for this configuration. Its geometry is shown in the right panel of figure~\ref{fig:Tetrahedra}. 

\begin{figure}
    \centering
    \includegraphics[width=\textwidth]{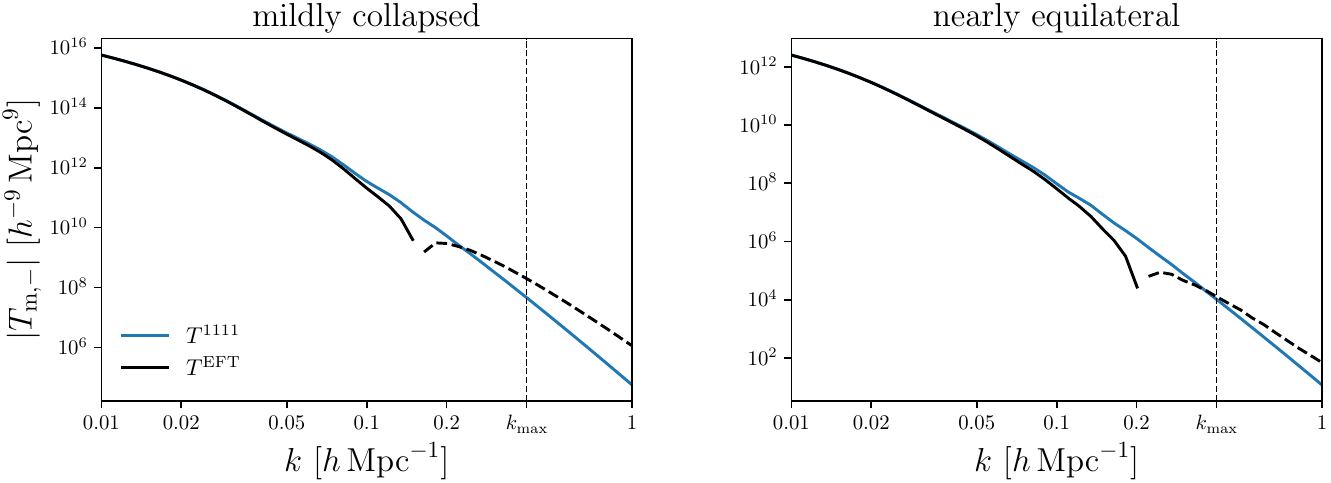}
    \caption{Linear (blue) and 1-loop EFT (black) parity-odd matter trispectra at $z=0.5$ as functions of the overall scale $k$ at fixed shape: the mildly collapsed configuration [eq.~\eqref{eq:PeakConfiguration}] ({\it left}) and the nearly equilateral configuration [eq.~\eqref{eq:ComparisonConfiguration}] ({\it right}). Solid (dashed) lines denote positive (negative) values. The vertical line marks $k_{\max}=0.4~h\,\mathrm{Mpc}^{-1}$, the largest wavenumber used to fit the EFT counterterm. We use $m/H=10$ and $\kappa/H=9.8$.}
    \label{fig:NonlinearConfigurations}
\end{figure}

\paragraph{Nonlinear evolution.}
Figure~\ref{fig:NonlinearConfigurations} shows the nonlinear evolution of the parity-odd matter trispectrum at redshift $z=0.5$ for the mildly collapsed and nearly equilateral momentum configurations with $m/H=10$ and $\kappa/H=9.8$. In both cases, the momentum ratios are held fixed while the overall momentum scale $k$ is varied, allowing us to study the scale dependence of nonlinear gravitational corrections at a fixed tetrahedral shape.

For the mildly collapsed configuration in the left panel of figure~\ref{fig:NonlinearConfigurations}, the 1-loop EFT prediction closely follows the linear trispectrum on large scales, with relative deviations of approximately $9\%$ at $k=0.05\,h\,\mathrm{Mpc}^{-1}$ and $40\%$ at $k=0.1\,h\,\mathrm{Mpc}^{-1}$. At larger wavenumbers, nonlinear gravitational evolution progressively suppresses the signal and modifies its scale dependence. In particular, the evolved trispectrum crosses zero around $k\simeq 0.16~h\,\mathrm{Mpc}^{-1}$, changing sign while the linear contribution remains positive. Beyond this scale, the nonlinear contribution becomes increasingly important relative to the linear prediction.

The nearly equilateral configuration on the right panel of figure~\ref{fig:NonlinearConfigurations} exhibits a similar agreement between the linear and nonlinear predictions on large scales, but with a substantially smaller overall amplitude. The relative deviations reach approximately $10\%$ at $k=0.05\,h\,\mathrm{Mpc}^{-1}$ and $33\%$ at $k=0.1\,h\,\mathrm{Mpc}^{-1}$. At larger wavenumbers, nonlinear corrections produce a deep minimum and sign reversal around $k\simeq0.20\,h\,\mathrm{Mpc}^{-1}$. The evolved trispectrum subsequently recovers part of its amplitude before changing sign again at larger $k$. The different positions of these features show that the nonlinear corrections depend on the geometry of the external momenta.

These results highlight the importance of accounting for nonlinear gravitational clustering when extending model-dependent searches for primordial parity violation to smaller scales. Although the mildly collapsed configuration exhibits a larger trispectrum amplitude, the configuration maximising the primordial SNR needs not maximise that of the evolved matter trispectrum. A quantitative comparison of their observational sensitivity therefore requires the full trispectrum covariance.

\subsection{Collider signal}
\label{subsec:collider_signal}
We now investigate whether the characteristic cosmological collider signatures of the primordial parity-odd trispectrum survive nonlinear gravitational evolution, and how they depend on the mass $m$ and chemical potential $\kappa$ of the exchanged vector field. In particular, we focus on the evolution of the oscillatory features and their modification by nonlinear mode coupling.

We adopt the momentum parametrisation introduced in eq.~\eqref{eq:kin}, with fixed external magnitudes
\begin{equation}
    (k_1,k_2,k_3,k_4)
    =k(1,0.97,0.8,0.82)\,,
    \qquad
    \psi=-\frac{\pi}{2} \,.
    \label{eq:ColliderConfiguration}
\end{equation}
This configuration is chosen to allow a broad range of kinematically accessible values of $k/s$, particularly toward the collapsed limit, where the collider oscillations become prominent. We vary the diagonal momentum $s$ while keeping the four external magnitudes fixed. The corresponding 1-loop corrections are evaluated using the numerical procedure described above. 

\begin{figure}
    \centering
    \includegraphics[width=\textwidth]{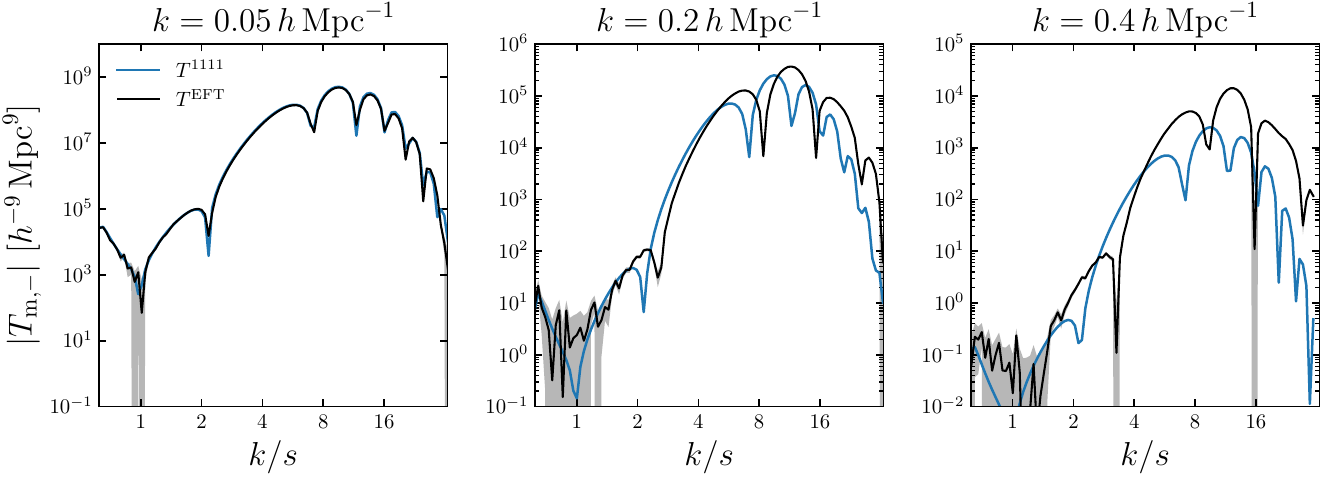}
    \caption{Collider oscillations in the parity-odd matter trispectrum at $z=0.5$, along the family [eq.~\eqref{eq:ColliderConfiguration}] with $k=0.05$, $0.2$, and $0.4~h\,\mathrm{Mpc}^{-1}$ (\textit{left} to \textit{right}). We show the absolute values of the linear (blue) and 1-loop EFT (black) trispectra, with the Monte Carlo uncertainty of the latter in grey. Unlike in figures~\ref{fig: primordial template}, \ref{fig:fullchannels}, \ref{fig:fullparams} and \ref{fig:NonlinearConfigurations}, the negative values are not highlighted by dashed lines. However, the sign switches can still appear as downward spikes. Figure~\ref{fig:PhaseShiftMatterTrispec_lin_yaxis} in appendix~\ref{app: linear scale} shows the same on a linear axis. We use $m/H=3$ and $\kappa/H=2$.}
    \label{fig:PhaseShiftMatterTrispec}
\end{figure}

\paragraph{Nonlinear evolution of collider oscillations.}
We first consider $m/H=3$ and $\kappa/H=2$. Figure~\ref{fig:PhaseShiftMatterTrispec} compares the linear and 1-loop EFT matter trispectra at different fixed scales $k$, from the linear to the mildly nonlinear regime. The primordial collider oscillations remain visible in the matter trispectrum, although their structure is progressively modified by nonlinear gravitational evolution. At $k=0.05~h\,\mathrm{Mpc}^{-1}$, the nonlinear prediction closely follows the linear signal over all the configurations considered. At larger $k$, the oscillatory minima become increasingly displaced and partially filled, leading to changes in the phase and frequency of the observed oscillations.

For fixed dimensionless momentum ratios, the primordial collider phase is independent of the overall momentum scale $k$. The increasing differences between the linear and nonlinear predictions therefore
arise from the scale-dependent gravitational corrections, rather than from a change in the underlying primordial oscillation frequency.

The corresponding plots with a linear vertical axis are presented in appendix~\ref{app: linear scale}, providing a clearer comparison of the absolute amplitudes of the linear and nonlinear contributions.

\begin{figure}
    \centering
    \includegraphics[width=0.5\linewidth]{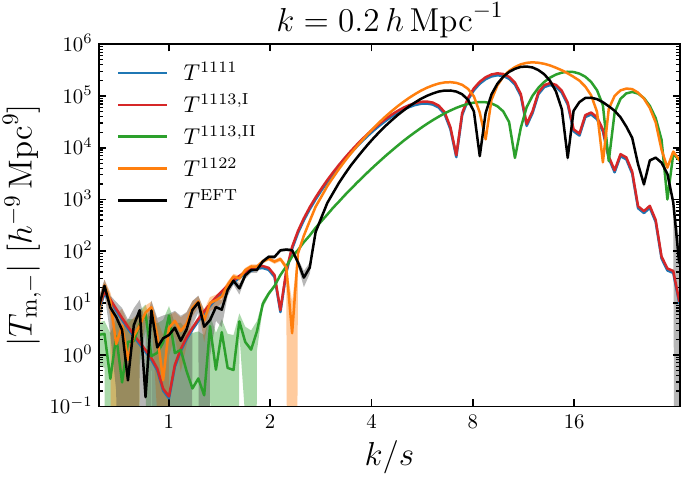}
    \caption{Anatomy of the 1-loop correction at $z=0.5$, along the family [eq.~\eqref{eq:ColliderConfiguration}] with $k=0.2~h\,\mathrm{Mpc}^{-1}$: the linear term (blue), $T_{\text{m}, -}^{1113, \text{I}}$ (red), $T_{\text{m}, -}^{1113, \text{II}}$ (green), $T_{\text{m}, -}^{1122}$ (orange) and the full EFT result (black). The shaded areas show Monte Carlo uncertainties. Each nonlinear contribution already includes its permutations. We plot again the absolute value $|T_{\mathrm{m,-}}|$. Unlike in figures~\ref{fig: primordial template}, \ref{fig:fullchannels}, \ref{fig:fullparams} and \ref{fig:NonlinearConfigurations}, the negative values are not highlighted by dashed lines. However, the sign switches can still appear as downward spikes. Since $T_{\text{m}, -}^{1113, \text{I}}=-1.09\, T_{\text{m}, -}^{1111}$ here, the red curve lies almost on top of the blue one. We use $m/H=3$ and $\kappa/H=2$.}
    \label{fig:PhaseShiftMatterTrispec_AllContri}
\end{figure}

\paragraph{Origin of the phase shifts.}
To identify the contributions responsible for these modifications, we show the individual 1-loop terms at $k=0.2~h\,\mathrm{Mpc}^{-1}$ in figure~\ref{fig:PhaseShiftMatterTrispec_AllContri}. The $T_{\mathrm{m},-}^{1113,\mathrm{I}}$ contribution is proportional to the linear trispectrum and therefore preserves its oscillatory structure when the external momentum magnitudes are fixed. The same is true of the leading EFT counterterm. By contrast, $T_{\mathrm{m},-}^{1113,\mathrm{II}}$ and $T_{\mathrm{m},-}^{1122}$ involve convolutions of the primordial trispectrum over internal momentum configurations. These non-factorisable corrections sample primordial trispectra with different internal momentum magnitudes and exchange momenta. Consequently, their oscillatory contributions do not need to have the same phase as the trispectrum evaluated at the external configuration. Their interference with the linear signal shifts the positions of the oscillatory minima and modifies their frequency. The numerical results therefore show that nonlinear gravitational evolution does not simply rescale the primordial collider signal, but can also change its characteristic shape.

The origin of the phase shifts can be illustrated using a simplified primordial template 
\begin{equation}
    T_{\mathrm{lin}}(x)=A\sin(\omega x),
    \label{eq:toymodel}
\end{equation}
where $x=k/s$, $A$ is its amplitude and $\omega$ its frequency. The non-factorisable loop contributions can schematically be written as
\begin{equation}
    T_{\mathrm{loop}}(x) = \int_{\bm q}\mathcal W(\bm q,x) \sin[\omega(x+\Delta(\bm q,x))],
\end{equation}
where $\mathcal W$ contains the momentum-dependent amplitude, power spectrum, and gravitational mode-coupling kernels, while $\Delta$ describes the change in the oscillation argument due to the internal momentum configuration. Expanding the sine gives
\begin{equation}
    T_{\mathrm{EFT}}(x) = [Z(xs) A+ I_c(x)]\sin(\omega x)+ I_s(x)\cos(\omega x),
\end{equation}
where $Z(xs)$ includes the factorisable correction and the EFT counterterm and 
\begin{equation}
    \begin{aligned}
        I_c(x)&=\int_{\bm q}\mathcal W(\bm q,x) \cos[\omega\Delta(\bm q,x)],\\
        I_s(x)&=\int_{\bm q}\mathcal W(\bm q,x) \sin[\omega\Delta(\bm q,x)].
    \end{aligned}
\end{equation}
Equivalently, we can write
\begin{equation}
    T_{\mathrm{EFT}}(x) = A_{\mathrm{EFT}}(x) \sin[\omega x+\delta(x)],
\end{equation}
with
\begin{equation}
    \begin{aligned}
        A_{\mathrm{EFT}}(x) &=\sqrt{[Z(xs)A+I_c(x)]^2+I_s^2(x)},\\
        \delta(x)&=\arctan\left(\frac{I_s(x)}{Z(xs)A+I_c(x)}\right).
    \end{aligned}
\end{equation}
Thus, the phase shift arises because the loop integral combines primordial oscillations evaluated at different momentum configurations. Their momentum-dependent weights generally lead to a nonvanishing cosine contribution, $I_s(x)\neq0$, which shifts the oscillatory phase.

\begin{figure}
    \centering
    \includegraphics[width=\linewidth]{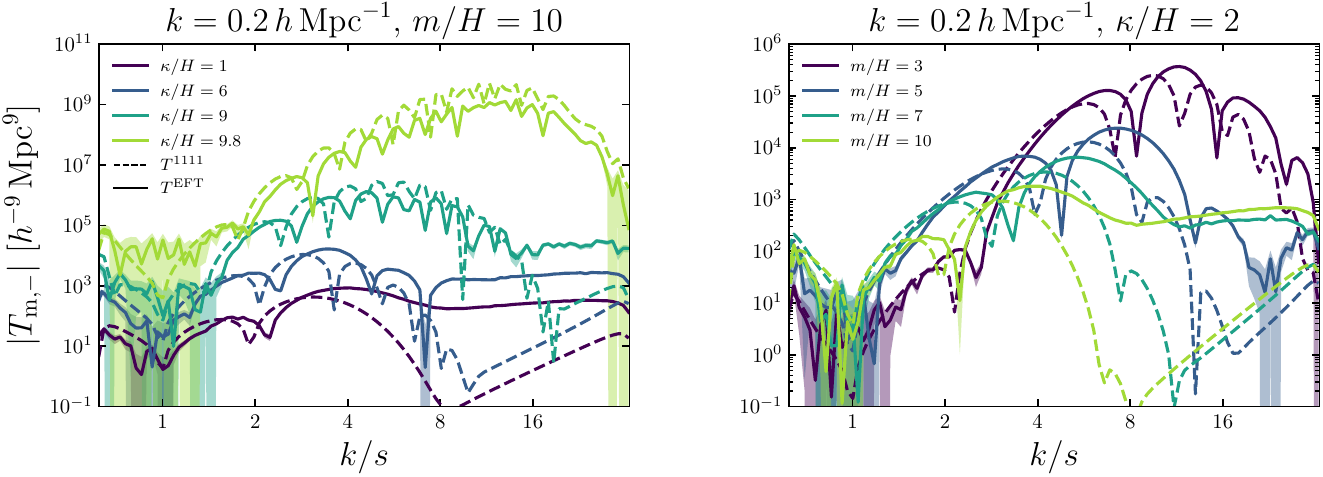}
    \caption{Dependence of nonlinearly evolved collider signals on the chemical potential (different colours in \textit{left}; $m/H=10$) and on the mass (different colours in \textit{right}; $\kappa/H=2$), at $z=0.5$, along the family [eq.~\eqref{eq:ColliderConfiguration}] with $k=0.2~h\,\mathrm{Mpc}^{-1}$. Solid and dashed lines show the 1-loop EFT trispectrum and the linear trispectrum, respectively. The shaded areas show Monte Carlo uncertainties. Unlike in figures~\ref{fig: primordial template}, \ref{fig:fullchannels}, \ref{fig:fullparams} and \ref{fig:NonlinearConfigurations}, the negative values are not highlighted by dashed lines. However, the sign switches can still appear as downward spikes. Figure~\ref{fig:varyingMassChemPot_lin_yaxis} in appendix~\ref{app: linear scale} shows the same on a linear axis.}
  \label{fig:varyingMassChemPot}
\end{figure}

\paragraph{Dependence on mass and chemical potential.} 
Figure~\ref{fig:varyingMassChemPot} shows the dependence of nonlinearly evolved collider signals on the vector mass $m/H$ and chemical potential $\kappa/H$ at $k=0.2~h\,\mathrm{Mpc}^{-1}$. On the left panel, we fix $m/H=10$ and vary $\kappa/H$, while on the right panel we fix $\kappa/H=2$ and vary $m/H$. 

The general behaviour follows the primordial template, as shown in figure~\ref{fig:fullparams}. Increasing the chemical potential or decreasing the vector mass generally reduces the exponential suppression of the collider signal, allowing a larger amplitude and more pronounced oscillatory features. In particular, each exchange channel contains a factor of the form
\begin{equation}
    \exp\left[-\frac{\cs K_T}{H\ell}\sqrt{m^2-\kappa^2}\right]
    \exp\left[-\i\frac{\cs\kappa K_T}{H\ell}\right],
    \qquad \ell\in\{s,t,u\}\,.
\end{equation}
The first exponential controls the damping as the corresponding internal momentum becomes soft, while the second produces oscillations whose characteristic frequency is set by the chemical potential. The vector mass primarily affects the damping and resonance structure. Since the full trispectrum includes all three exchange channels, the observed oscillatory features also depend on their relative contributions, which can modify the amplitude and positions of the oscillatory minima.

For larger masses or smaller chemical potentials, the primordial trispectrum becomes strongly suppressed in certain momentum configurations, particularly at large $k/s$. In these regions, nonlinear corrections appear to enhance the signal substantially, as seen in figure~\ref{fig:varyingMassChemPot}. However, the corresponding plots with a linear vertical axis (figure~\ref{fig:varyingMassChemPot_lin_yaxis} in appendix~\ref{app: linear scale}) show that this enhancement occurs where the linear trispectrum is already nearly zero. This behaviour can be understood from nonlinear gravitational mode coupling. While the linear trispectrum is suppressed at a particular external momentum configuration, the non-factorisable loop corrections involve integrals over other momentum configurations where the primordial signal can be much larger.
Provided that the SPT kernels are not strongly suppressed in these regions, such configurations can contribute appreciably to the loop integrals.
Consequently, even relatively small nonlinear contributions can dominate the locally suppressed linear signal, effectively filling its minima and modifying the observed collider oscillations. Thus, the large relative deviations do not necessarily imply strong gravitational nonlinearities, but rather reflect the redistribution of the primordial signal across momentum configurations.

These results demonstrate that the collider oscillations survive nonlinear gravitational evolution, although their amplitude, phase, and frequency are modified toward smaller scales. Nonlinear mode coupling can suppress the oscillatory peaks while filling regions where the primordial signal is strongly suppressed. As illustrated by the toy model in eq.~\eqref{eq:toymodel}, the direction of the phase shift depends on the sign of the sine-weighted loop contribution $I_s(x)$, which is determined by the primordial phase differences and their weighting by the gravitational kernels and power spectrum. Moreover, the variation of this contribution with $k/s$ changes the frequency of the oscillations. Accounting for these effects is therefore essential when using parity-odd matter statistics to constrain the mass and chemical potential of additional fields during inflation.

\section{Conclusions}
\label{sec:conclusions}

The parity-odd matter trispectrum provides a promising probe of new particles and parity-violating interactions during inflation. However, nonlinear gravitational evolution modifies the primordial signal and must be taken into account when interpreting its signatures in the LSS. In this work, we applied our 1-loop EFTofLSS framework to a physically motivated primordial trispectrum generated by the exchange of a massive vector field with a helical chemical potential. We found that the full primordial template, including all three exchange channels, is enhanced in mildly collapsed configurations. The trispectrum vanishes when three external momentum magnitudes coincide, while the crossed channels produce a power-law tail in the deeply collapsed limit, where the resonant contribution is exponentially suppressed.

We found that nonlinear corrections modify both the amplitude and momentum dependence of the parity-odd matter trispectrum. These modifications depend on the kinematic configuration of the trispectrum and can become significant even on relatively large scales, with deviations from the linear prediction reaching approximately $30$--$40\%$ already at $k=0.1\,h\,\mathrm{Mpc}^{-1}$ for the configurations considered. In particular, nonlinear gravitational evolution can change the sign of the trispectrum, demonstrating that its effects cannot generally be described by a simple rescaling of the primordial signal.

We also showed that the characteristic collider oscillations survive nonlinear gravitational evolution, although their phases and amplitudes are modified. The phase shifts arise from loop contributions that couple different momentum configurations. When the primordial signal is strongly suppressed in a particular configuration, these contributions can fill its minima and produce large relative deviations from the linear prediction. This effect does not necessarily imply large gravitational nonlinearities, but reflects the redistribution of the primordial signal through nonlinear mode coupling. Consequently, the observed oscillatory features may differ from their primordial form, which is important when using them to constrain the mass and chemical potential of the exchanged field.

Our results provide a step towards a more realistic description of parity-odd cosmological collider signatures in the LSS. The present analysis is restricted to the underlying matter distribution and to 1-loop order. Future work should extend these predictions to biased galaxy tracers and redshift space, and investigate their detectability using realistic survey covariances. A more accurate treatment of nonlinear evolution, including higher-order corrections and IR resummation where necessary, will also be important. Furthermore, computing the primordial parity-odd 5-point function would allow us to include the $T_{\mathrm{m},-}^{1112}$ contribution, which is not determined by the trispectrum template considered here. These developments will help determine whether primordial parity violation and the properties of additional fields during inflation can be constrained through higher-order correlations of the late-time Universe.

\acknowledgments
We thank Toshiki Kurita, Jiamin Hou, Huy Nguyen, Pritha Paul, John Turan and Sijin Chen for helpful discussions. This work was funded in part by the Deutsche Forschungsgemeinschaft (DFG, German Research Foundation) under Germany’s Excellence Strategy---EXC-2094/2-390783311. EK is funded in part by the European Research Council (ERC) under the European Union's Horizon 2020 research and innovation program (NewPhysCMB, Grant agreement No. 101264428).
DW is funded by the Max Planck-IAS-NTU Center for Particle Physics, Cosmology and Geometry, and by the European Union (ERC, UNIVERSE+, 101118787). {\small Views and opinions expressed are however those of the author(s) only and do not necessarily reflect those of the European Union or the European Research Council Executive Agency. Neither the European Union nor the granting authority can be held responsible for them.}

\appendix
\section{Collider oscillations and parameter dependence on a linear axis}
\label{app: linear scale}
\begin{figure}
    \centering
    \includegraphics[width=\linewidth]{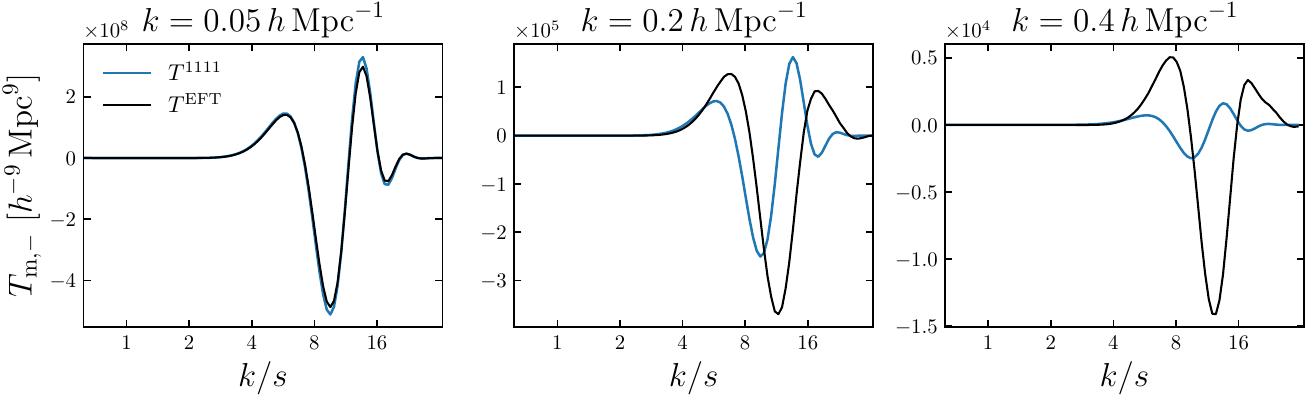}
    \caption{
    Same as figure~\ref{fig:PhaseShiftMatterTrispec}, but with a linear vertical axis. The blue and black curves represent
    the linear and 1-loop EFT matter trispectra, respectively, for $k=0.05$, $0.2$, and $0.4~h\,\mathrm{Mpc}^{-1}$ from left to right.}
    \label{fig:PhaseShiftMatterTrispec_lin_yaxis}
\end{figure}

Figures~\ref{fig:PhaseShiftMatterTrispec_lin_yaxis} and \ref{fig:varyingMassChemPot_lin_yaxis} present the collider signals discussed in section~\ref{subsec:collider_signal} using a linear vertical axis. This representation preserves the signs of the trispectra and allows a more direct comparison of the absolute amplitudes of the linear and nonlinear contributions. Figure~\ref{fig:PhaseShiftMatterTrispec_lin_yaxis} shows the scale dependence of the collider oscillations. The nonlinear corrections are small at $k=0.05~h\,\mathrm{Mpc}^{-1}$, while at larger wavenumbers they shift the oscillatory peaks and minima and modify their amplitudes.

\begin{figure}
    \centering
    \includegraphics[width=0.5\linewidth]{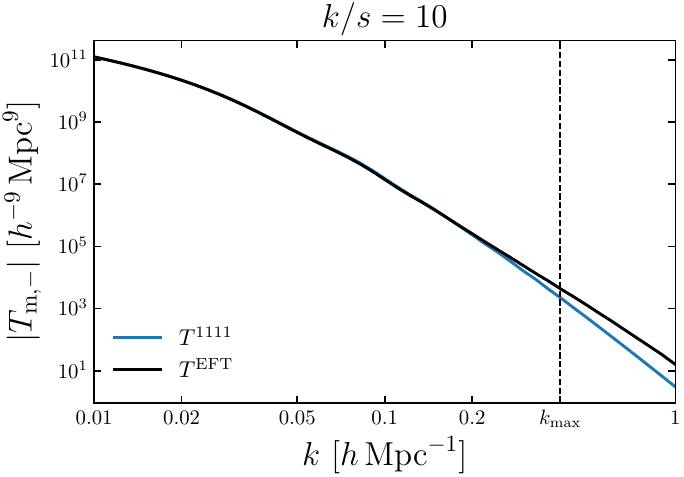}
    \caption{Linear (blue) and 1-loop EFT (black) trispectra at $z=0.5$, as functions of $k$ along the family [eq.~\eqref{eq:ColliderConfiguration}] at fixed $k/s=10$, for $m/H=3$ and $\kappa/H=2$. The vertical line marks $k_{\max}=0.4~h\,\mathrm{Mpc}^{-1}$.}
    \label{fig:FixedRatioScaleDependence}
\end{figure}

\begin{figure}
    \centering
    \includegraphics[width=\textwidth]{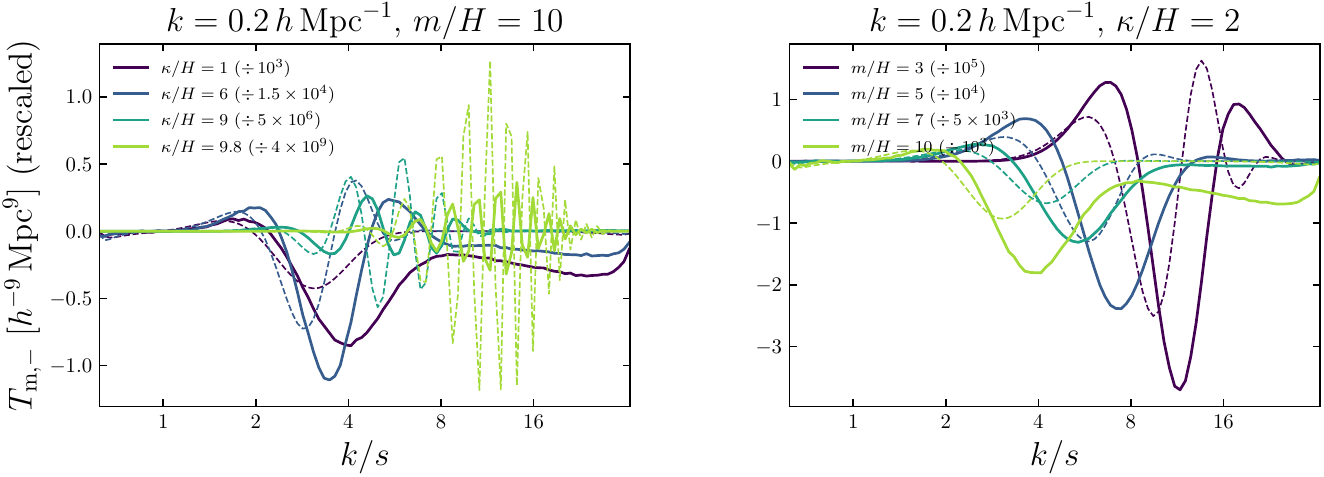}
    \caption{Same parameter dependence as in figure~\ref{fig:varyingMassChemPot}, but with a linear vertical axis. The solid and dashed curves represent the 1-loop EFT and linear matter trispectra, respectively. The left panel varies $\kappa/H$ at fixed $m/H=10$, while the right panel varies $m/H$ at fixed $\kappa/H=2$. The curves are rescaled by the factors indicated in the legends to facilitate comparison of their oscillatory features.}
  \label{fig:varyingMassChemPot_lin_yaxis}
\end{figure}

\paragraph{Scale dependence at fixed momentum configuration.}
As an additional consistency check, we study the scale dependence of the 1-loop contributions at fixed $k/s=10$. The shape of the momentum tetrahedron is therefore held fixed while its overall scale is varied. Figure~\ref{fig:FixedRatioScaleDependence} shows that the nonlinear corrections become increasingly important at larger wavenumbers.

Finally, figure~\ref{fig:varyingMassChemPot_lin_yaxis} illustrates the dependence on the vector mass and chemical potential. The linear-scale representation shows that large relative deviations in figure~\ref{fig:varyingMassChemPot} can occur where the linear signal is nearly zero. In these configurations, even relatively small nonlinear contributions from mode coupling can fill the suppressed primordial signal and modify the observed oscillations.

\clearpage

\bibliographystyle{JHEP}
\bibliography{references}

\end{document}